\documentclass{article}
\usepackage{iclr2027_conference,times}
\usepackage[T1]{fontenc}

\usepackage{microtype}
\usepackage{graphicx}
\usepackage{subcaption}
\usepackage{booktabs}
\usepackage{hyperref}
\hypersetup{hidelinks}
\usepackage{url}

\usepackage{amsmath}
\usepackage{amssymb}
\usepackage{mathtools}
\usepackage{amsthm}
\usepackage{algorithm}
\usepackage{algorithmic}

\newtheorem{definition}{Definition}
\newtheorem{proposition}{Proposition}
\newcommand{\repourl}{https://github.com/KyosukeTakami/ClassNetBench}
\newcommand{\OpenWeightResult}{Across both public datasets (Table~\ref{tab:openweight}; two seeds per cell, $0\%$ parse fallback) Qwen3-VL-32B reproduces the closed-model pattern cell by cell. \emph{T0 shows no detectable policy effect} (s50: modularity error $0.170$ vs.\ twin $0.169$, ER $0.177$; Knecht: $0.092$ vs.\ twin $0.056$). \emph{T2's clustering improvement replicates} on both datasets (s50: $0.306$ vs.\ twin $0.410$, ER $0.436$; Knecht: $0.147$ vs.\ $0.289$, $0.281$; $p_{\text{ER}}<.001$ in both) and persists at matched edge counts. \emph{T3 behaves as for the closed models}: an apparent modularity gain on sparse s50 at the observed projection ($0.121$ vs.\ twin $0.169$) that disappears at matched density ($0.123$ vs.\ $0.134$, $p{=}.32$), and no gain on dense Knecht. With two seeds the one-sided twin test cannot reach $\alpha{=}.05$ (exact floor $1/6$; $1/3$ two-sided): these are directional replications, not certified effects, with a proper test only against ER.}
\newcommand{\err}{\mathrm{err}}

\title{When Do LLM Agents Reproduce Human Social Structure? \\
       An Identifiability Audit of Generative Social Simulators}

\author{Kyosuke Takami\thanks{Correspondence: \texttt{takami-k75@ex.osaka-kyoiku.ac.jp}} \\
Osaka Kyoiku University \\
\And
Masahiko Haruno \\
Center for Information and Neural Networks}

\iclrfinalcopy % needed so that the author block is printed; the header is overridden below
\begin{document}

\maketitle
\lhead{Preprint.}

\begin{abstract}
Large language models (LLMs) are increasingly used as agents to simulate human societies, and such simulators are often evaluated by whether the social structures they generate resemble real ones. However, realistic-looking social structure does not necessarily imply realistic agent behavior: the observed structure may arise from simulator architecture or even from superficial features of the prompt. We introduce the \textbf{Simulator Identifiability Audit}, a framework for testing whether emergent social structure is actually attributable to an LLM agent policy. The audit compares each simulator with an architecture-matched random twin that replaces LLM choices by chance while holding the rest of the simulator fixed, evaluates both at matched edge counts, and permutes labels to separate effects of simulated individuals from effects of their representations.

Across six social-simulation architectures, real and synthetic social networks, three commercial LLM providers, and an open-weight model, we find three consistent patterns. First, a minimal persona-agent architecture distilled from recurring design choices in published simulators is structurally silent: at matched edge counts, no evaluated component's fit error differs detectably from its random twin's (four of six mean errors are twin-equivalent within declared margins; degree and clustering are undetermined). Second, exposing peer traits makes the policy detectable, improving clustering through convergent selection of the same trait-attractive peers rather than homophily, while degrading degree structure. Third, apparent successes can be artifacts: memory-driven community formation disappears at matched edge counts, while names and list positions systematically bias partner selection, with female-associated names selected up to $8.7\times$ as often as male-associated names in a synthetic-name probe with 30-candidate lists.

We release \textbf{ClassNetBench}, a benchmark for separating agent effects from simulator and presentation effects in generative social simulation.
\end{abstract}

\section{Introduction}
\label{sec:intro}

LLM-based generative agents produce believable social behavior \citep{park2023generative} and are moving from demonstration to application. In education, simulated classrooms are proposed for studying pedagogy and piloting interventions \citep{zhang2025simclass,lin2026edumirror}, validated by \emph{believability}: human judges cannot tell simulated episodes from real ones. When such a simulation then reproduces the structure of a real network---its communities, its popular and isolated members---the reproduction is read as evidence that the agents \emph{behaved socially}, and the applications that matter (finding isolated students, composing groups, forecasting interventions) are built on that reading. This paper is about what that reading requires. Its question is not whether LLM agents \emph{can} be social, but:
\begin{center}
\emph{By what criterion may an observed social structure count as evidence that the agents produced it---\\ rather than the simulator, or the words it happened to use?}
\end{center}

Our answer is eliminative. We do not define social behavior; we identify what else could have produced the structure and ask whether it has been ruled out. Three rivals stand between structure and agent: the \emph{machinery} (accumulating edge weights and keeping the strongest ties yields community-like structure even from \emph{random} choices); the \emph{presentation} (models prefer certain labels and list positions regardless of who carries them); and \emph{impossibility} (agents shown bare identifiers---no channel through which persons become knowable to one another---cannot select on attributes, however capable the model). Until each is excluded the observation says nothing about the agents; for the minimal template, we show, none is.

\begin{figure}[t]
\centering
\includegraphics[width=0.68\textwidth]{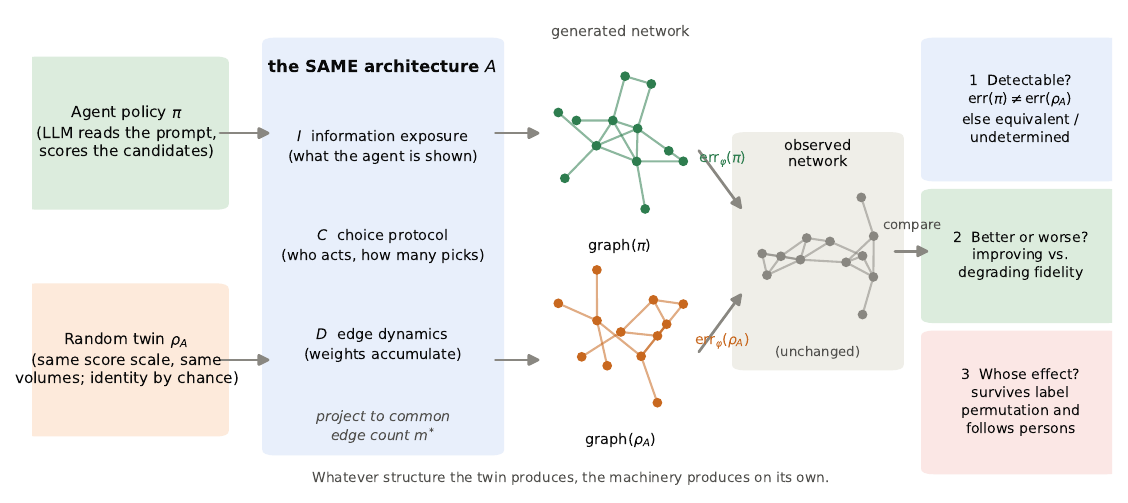}
\caption{\textbf{The Simulator Identifiability Audit.} A simulator is $S=(A,\pi)$: architecture $A=(I,C,D)$ plus agent policy $\pi$. The policy and its random twin (same score scale and selection volumes, choosing at random) run through the \emph{same} architecture; each generated network is projected to the cell's common edge count $m^{*}$ and scored as component errors against the unchanged observed network. Stage~1: does the policy change the error (Def.~\ref{def:pi})? Stage~2: in which direction? Stage~3: does an improvement survive label permutation and follow persons (Def.~\ref{def:sa})?}
\label{fig:framework}
\end{figure}

\textbf{Making the criterion operational} (Fig.~\ref{fig:framework}). The agent policy's behavior is the quantity of interest; the distribution of graph statistics is the observable. The central control is a \emph{volume-matched random twin}: the same simulator, score scale, and selection volumes, choosing at random. Against it we ask, per structural component: Is the policy \emph{detectable} at all? Does a detected effect \emph{improve or degrade} fidelity? Is an improvement \emph{attributable to the simulated individuals} rather than to the labels they wear (Defs.~\ref{def:pi}--\ref{def:sa})? Three devices carry the argument---the twin, comparison at matched edge counts, and label permutation; everything else (shuffle and scale-matched twins, equivalence margins, density sweeps) is a robustness check and lives in Appendix~\ref{app:protocol}. ``Identifiability'' is operational and null-relative throughout: distinguishability from the twin, not classical identifiability (Appendix~\ref{app:protocol}); the only global claims are the architecture-level impossibility results (Props.~\ref{prop:info}--\ref{prop:memory}).

\textbf{Testbed.} Classroom friendship networks are an ideal proving ground: small ($n{=}23$--$50$), trait-instrumented, with robust regularities---heterogeneous degrees, communities, clustering, extraversion--degree coupling \citep{selfhout2010emerging,feiler2015popularity}. The program spans a private four-classroom study (160 students), two public SIENA datasets, and planted-mechanism synthetics; six architectures toggling information, choice-volume, memory, and backbone axes; and LLMs from three providers plus an open-weight model ($\sim$350 runs, $\sim$90k decisions, plus a 30.4k-decision probe).

\textbf{Contributions.}
(1)~\emph{Framework} (\S\ref{sec:framework}): a three-stage separation of policy \emph{detectability}, \emph{fidelity effect}, and \emph{social attribution}; the volume-matched random twin (and a stronger decision-level shuffle twin) as architecture-matched nulls; equivalence margins; and five architectural principles (P1--P3 proved, P4--P5 empirical) with pre-specified predictions.
(2)~\emph{The attribution matrix} (\S\ref{sec:matrix}): LLM policies do not reproduce edge volume---with memory or a backbone they form 35--56\% fewer distinct ties than the observed network while their twins form nearly all---so every comparison is made at matched edge counts. There, T0, a minimal architecture distilled from recurring design choices in published simulators (Appendix~\ref{app:survey}) and the audit's lower bound, is structurally silent, as P1--P3 predict; where peer traits make the policy detectable, they improve exactly one component---clustering, via \emph{convergent popularity selection} rather than homophily, following persons rather than labels---while degrading degree, assortativity, and isolation; memory instead concentrates ties, and its apparent community gain is an edge-volume deficit in disguise.
(3)~\emph{Presentation artifacts} (\S\ref{sec:artifacts}): to our knowledge the first systematic characterization of identifier preference and positional bias in \emph{network-generating} LLM agents (both known in ranking and recommendation \citep{sakunkoo2025name,bito2025position}), localized by a two-space permutation test---\emph{the model prefers labels, not students}---with fairness-relevant loadings of human names.
(4)~\emph{ClassNetBench} (\S\ref{sec:bench}): the audit as a benchmark, requiring no private data.

\section{Related Work}
\label{sec:related}

\textbf{LLM social simulation and its critics.} Generative-agent systems simulate social networks and media dynamics \citep{park2023generative,gao2023s3,tornberg2023simulating} and educational settings \citep{zhang2025simclass,lin2026edumirror}, with surveys in \citet{mou2026individual,gao2024survey}. A critical literature holds that role-play plausibility does not imply behavioral validity and that collective outcomes are often dominated by protocols and priors rather than the model \citep{li2026agents,madden2025evaluating}; audits find high sensitivity to implementation choices \citep{ye2026stop}, operational validation against platform data exists \citep{tomasevic2025operational}, and validation is named the field's central open problem \citep{larooij2025validation}. Emerging audits target behavioral paths and action provenance \citep{pandey2026reason,liao2026auditing}. Closest in spirit is SimBench \citep{hu2026simbench}, which standardizes whether LLMs reproduce \emph{human behavior} across 20 datasets. We ask a complementary, upstream question: when a multi-agent simulator appears to reproduce social \emph{structure}, is that structure attributable to the agent policy at all? SimBench audits the map from human behavior to LLM behavior; we audit the map from LLM policy, through the simulator architecture, to emergent structure. \citet{takami2026rule} introduced a calibrated rule-based and LLM-agent simulation framework for classroom social networks and evaluated its structural fidelity; the present audit asks instead whether apparent fidelity is attributable to the agent policy at all.

\textbf{Validation standards for generative network models.} Network science accepts a generative model when it beats constrained randomness: Erd\H{o}s--R\'enyi \citep{erdos1959random} controls size and density; degree-preserving rewiring controls the degree sequence \citep{maslov2002specificity}; statistical models (SAOMs, ERGMs) give attribute-informed references \citep{snijders2010introduction}; pattern-oriented modeling demands multi-pattern fit \citep{grimm2005pattern}. We adopt this standard (conditioned references as baselines or diagnostics, never competitors) and add the two controls LLM policies require.

\section{The Simulator Identifiability Audit}
\label{sec:framework}

\textbf{Two parts of a simulator.} A generative social simulator is a pair $S=(A,\pi)$. The \emph{architecture} $A=(I,C,D)$ is everything that is not the agent's judgment: information exposure $I$ (what a decision context reveals---own attributes, alter attributes, interaction history, and in what surface form), choice protocol $C$ (who acts when and selects how many alters), and edge dynamics $D$ (how choices become graph state: weight accumulation, new-edge gating, deduplication, projection). The \emph{agent policy} $\pi$ maps decision contexts to choices---an LLM, a rule, or random.

\begin{figure}[t]
\centering
\includegraphics[width=0.58\textwidth]{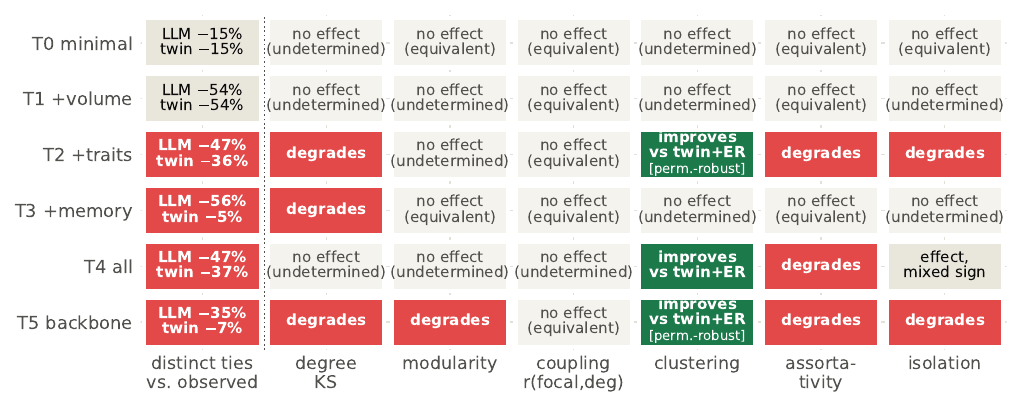}
\caption{\textbf{Three-stage attribution matrix at matched edge counts} (in-vivo grid; GPT-4o-mini; all arms projected to the cell's $m^{*}$, Table~\ref{tab:mstar}). First column: mean shortfall of distinct ties relative to the observed edge count for the LLM and its twin (red: the LLM falls short by at least 5 points more than its twin). Stage~1: does the policy change the component \emph{error} relative to its twin (two-sided stratified permutation, Holm)---the fit error, not the raw statistic (Table~\ref{tab:raw})? Non-detections are ``equivalent'' if the 90\% CI lies within half the between-classroom SD of the observed statistic, else ``undetermined'' (degree KS is never called equivalent). Stage~2: improving (dark green also beats ER) or degrading. Stage~3: [perm.-robust] = the label-permuted policy itself beats the twin. Observed-density projection: Fig.~\ref{fig:matrix_mobs}.}
\label{fig:matrix}
\end{figure}

\textbf{What is measured.} Evaluation computes six structural components $\Phi$ as discrepancies from an observed network: degree-distribution KS, modularity, trait--position coupling $r(\text{focal},\text{degree})$, clustering, degree assortativity, and isolate rate. Components are kept separate. All arms are compared \emph{at a common edge count}: within each (architecture, site) cell every generated network---policy, twin, references---is projected to its $m^{*}$ strongest edges, $m^{*}=\min\{m_{\text{obs}},\ \text{smallest distinct-edge count among the cell's policy and twin runs}\}$, while the observed network is left unchanged. The question is thus ``at equal edge volume, which generated network is closer to the observed statistics?''---necessary because concentrated LLM policies produce far fewer distinct ties than their twins (Appendix~\ref{app:protocol}). As $m^{*}$ differs across architectures, absolute errors compare within a cell (robustness checks: Appendix~\ref{app:protocol}). The audit thus separates two effects of a policy: on \emph{edge volume}---how many distinct ties form, reported as shortfall (Fig.~\ref{fig:matrix}, first column)---and on \emph{structure at equal volume}, the matched comparison; the observed-density projection (Fig.~\ref{fig:matrix_mobs}) shows their combination.

\textbf{The twin.} For any architecture $A$, the \emph{volume-matched random twin} $\tau_A$ shares $(I,C,D)$ exactly---the same candidate pools, selection protocol, memory bookkeeping, and edge dynamics under the same seeds---and replaces the policy's scores by chance (Algorithm~\ref{alg:twin}, Appendix~\ref{app:protocol}). Where the architecture fixes the selection volume (top-$k$; T5's quota), the twin's volume is identical by construction and its scores are Uniform$(0,1)$; drawing them from the model's own score sample instead changes no headline verdict (17/18 cell verdicts identical; the exception is T5 isolation, Appendix~\ref{app:protocol}). Where volume is score-dependent (threshold architectures T1, T2, T4), the twin draws scores i.i.d.\ from the audited model's empirical score distribution and per-decision selection counts from the audited runs of the same cell, so that neither score scale nor choice volume can separate the arms. It randomizes \emph{who is chosen} and nothing else. Whatever structure the twin produces, the machinery produces on its own.

\begin{definition}[policy effect on component error]\label{def:pi}
In words: \emph{does replacing the agent's choices by chance change how far the network is from the real one?} Formally, let $\tau_A$ be the architecture-matched random twin of $\pi$ under $A$, and $\err_\varphi(\cdot)$ the distance of component $\varphi$ from its observed value at matched edge count. The policy has a \emph{detectable effect on the $\varphi$-error} under $A$ on data $\mathcal{D}$ if $\err_\varphi(S(A,\pi)) \neq \err_\varphi(S(A,\tau_A))$ with statistical support (two-sided site-stratified permutation test, multiplicity-corrected; \S\ref{sec:protocol}). A detectable effect is \emph{fidelity-improving} if $\err_\varphi(S(A,\pi)) < \err_\varphi(S(A,\tau_A))$ and \emph{fidelity-degrading} otherwise. When no effect is detected, the \emph{mean error} is \emph{twin-equivalent} if the 90\% confidence interval of the pooled difference lies within a declared margin, and \emph{undetermined} otherwise. The object tested is the fit error, not the statistic: ``detectable'' throughout means an effect on the evaluated error; raw statistics can shift without it (two-sided raw-value tests, Table~\ref{tab:raw}). ``Structurally silent'' is shorthand for \emph{no component's error separates from the twin's at matched edge counts on these sites}; it is not a claim that the raw statistics, or components outside $\Phi$, are unchanged.
\end{definition}

Two cautions. Detectability is not merit: a policy can separate from its twin by making the network \emph{less} realistic (T5's degree structure below). And twin-equivalence bounds only the \emph{mean evaluated error}, not the generated structure or mechanism; without equivalence, a non-detection is just that.

\begin{definition}[label-permutation-robust improvement]\label{def:sa}
In words: \emph{does the improvement survive when we shuffle which label each simulated person wears?} A fidelity-improving effect on $\varphi$ is \emph{label-permutation-robust} if the \emph{label-permuted} policy (labels permuted per run, traits fixed) itself still improves on the twin (magnitude and CI reported) and the effect is not carried by presentation position. This is necessary, not sufficient, for attributing the improvement to simulated individuals: a policy clustering on label \emph{similarity} (shared prefixes) keeps aggregate modularity or clustering under relabeling while membership changes. Attribution to persons additionally requires that popularity follows persons across relabelings (two-space consistency, \S\ref{sec:artifacts}); we call an improvement \emph{person-attributable} only when both hold.
\end{definition}

\textbf{The product: a three-stage attribution matrix} (architectures $\times$ components). Stage~1, detectability; stage~2, fidelity effect; stage~3, attribution to simulated individuals rather than their labels. Surviving all three stages is what we mean by evidence that a structure is the agents': each stage excludes one rival source.

\textbf{Five architectural principles} link a simulator's design to which components \emph{could} be identifiable at all (P1--P3 proved as necessary conditions, Appendix~\ref{app:props}; P4--P5 empirical; each with a pre-specified prediction tested in \S\ref{sec:matrix}--\ref{sec:artifacts}):
\begin{itemize}\itemsep1pt\parskip0pt
\item \textbf{P1 (information).} If $I$ shows candidates as bare labels under attribute-exchangeable presentation (labels carrying no attribute information, e.g.\ a uniformly random relabeling), no policy can condition on \emph{alter} attributes (selection is exchangeable over candidates given surface forms; Prop.~\ref{prop:info}): homophily, attribute assortativity, and alter-driven clustering are unavailable to it, while effects of the ego's \emph{own} attributes are not excluded.
\item \textbf{P2 (volume).} Under uniform mandatory top-$k$ with deduplicating $D$ (repeats become weight, not degree) and independent, time-homogeneous selection, concentrating an agent's choices lowers its expected number of distinct partners (Prop.~\ref{prop:volume}); convergent choice across agents can additionally concentrate in-degree (\S\ref{sec:matrix}).
\item \textbf{P3 (memory).} A policy whose context excludes interaction history (and that carries no state of its own across rounds) cannot express reinforcement-driven community formation (Prop.~\ref{prop:memory})---a statement about which mechanism is expressible, not a guarantee that memoryless modularity gains are machinery (a policy can still cluster on static features, including labels), which is why the permutation control is also required.
\item \textbf{P4 (concentration).} Under deduplicating $D$, local closure and degree spread compete through the policy's concentration; lifting one constraint redistributes error, and axes need not compose.
\item \textbf{P5 (surface).} Policies carry preference mass over labels and positions; entity-level claims without decoupling controls are confounded.
\end{itemize}

\section{Audit Protocol and Experimental Program}
\label{sec:protocol}

\textbf{Protocol} (full version in Appendix~\ref{app:protocol}). Project every generated arm in a cell to the cell's common edge count $m^{*}$ and evaluate components separately. Compare the policy against conditional Erd\H{o}s--R\'enyi (chance), a degree-preserving diagnostic, a trait-informed dyadic logistic reference, and its own twin. Test with site-stratified permutation (10{,}000 permutations), Holm-corrected within family, reporting per-site direction, bootstrap CIs, equivalence margins for non-detections, and edge shortfall. Apply the attribution controls: label permutation with statistics in real-entity and displayed-label spaces, and the surface-form probe (\S\ref{sec:artifacts}).

\textbf{Data.} \emph{In-vivo}: four intact classrooms ($n{=}40$ each; 160 students) from a study in which all participating students provided consent to participate; directed friendship nominations, symmetrized by union (a tie exists if either student nominated the other) to match the undirected weighted graphs the simulator generates, reciprocity reported descriptively (Appendix~\ref{app:anchor}); Big Five and classroom-climate $z$-scores; focal trait extraversion. Raw data are not distributable; aggregates and code are released. \emph{Public}: Knecht classroom klas12b \citep{knecht2008friendship,snijders2010introduction} ($n{=}23$; focal: delinquency) and Glasgow s50, the 50-girl excerpt of the Teenage Friends and Lifestyle Study \citep{west1995background,michell1997girls,pearson2000smoke} ($n{=}50$; focal: sport)---modularity 0.67---both fetched at run time from the SIENA archive, never redistributed. \emph{Synthetic}: a planted-mechanism generator for mechanism-recovery checks.

\begin{table}[t]
\caption{Architectures: toggled axes and protocol.}
\label{tab:archs}
\vskip 0.05in
\centering
\footnotesize
\begin{tabular}{@{}lllll@{}}
\toprule
 & $I$ traits & $C$ volume & $M$ memory & $B$ backbone \\
\midrule
T0 minimal & -- & top-$k$ & -- & -- \\
T1 +volume & -- & threshold $\theta$ & -- & -- \\
T2 +traits & \checkmark & threshold $\theta$ & -- & -- \\
T3 +memory & -- & top-$k$ & \checkmark & -- \\
T4 all & \checkmark & threshold $\theta$ & \checkmark & -- \\
T5 backbone & \checkmark & quota & -- & fitted lognormal \\
\bottomrule
\end{tabular}
\vskip -0.1in
\end{table}

\textbf{Architectures (Table~\ref{tab:archs}).} \textbf{T0} is a minimal architecture distilled from recurring design choices in published simulators (Appendix~\ref{app:survey}): persona-conditioned agent, bare-ID candidate list, mandatory top-$k$ selection, weight-accumulating dynamics. \textbf{T1} adds volume freedom via a calibratable score threshold $\theta$ (prompt byte-identical to T0, Appendix~\ref{app:prompts}; instruction-based volume control was ignored in a pilot). \textbf{T2} adds alter traits to candidate entries; \textbf{T3} adds interaction memory (past-interaction counts, reciprocation flags); \textbf{T4} combines all three; \textbf{T5} is a backbone hybrid: per-agent activity quotas from a \emph{fitted} lognormal, with trait-aware single selections.

\textbf{Fairness by construction.} Every architecture is calibrated by the same procedure on its own random twin (no API), so none is tuned on LLM behavior while another is not; twin calibration also replaces replay recalibration, which memory architectures break (Appendix~E). Workhorse policy GPT-4o-mini (anchor study, Appendix~\ref{app:anchor}); in-vivo grid $6 \times \{\text{LLM},\text{twin}\} \times 4 \times 5$ seeds $=240$ runs plus a 60-run permutation arm, 0\% fallback.

\section{Results I: The Identifiability Matrix}
\label{sec:matrix}

\emph{Reading Fig.~\ref{fig:matrix}:} rows are architectures, columns components; blank = the LLM's choices made no detectable difference to that component's error; green = improved beyond the twin (dark: beyond chance too); red = made \emph{worse}; bracket = survives label permutation.

\textbf{First, edge volume: the policy does not reproduce how many distinct ties form (Fig.~\ref{fig:matrix}, first column).} At the observed-density projection, every architecture that lets the policy act on peer information or history yields far fewer distinct ties than the observed network---and than its own twin: T3 misses 56\% of $m_{\text{obs}}$ against 5\% for its twin, T5 35\% vs.\ 7\%, T2 47\% vs.\ 36\% (Table~\ref{tab:shortfall}). Where LLM and twin fall short alike (T0 15\%/15\%, T1 54\%/54\%) the shortfall is the machinery's. Concentration (P4) is the one policy signature visible before any component is examined, and the reason every comparison below is made at a common edge count.

\textbf{The minimal template is structurally silent, and its volume-only variant shows no detectable fidelity effect under the reported twin (T0, T1; P1--P3)---the predicted lower bound, observed.} T0 is not a claim about any deployed system but a distillation of design choices that recur across the surveyed simulators (Appendix~\ref{app:survey}); P1--P3 predict its silence, and the informative result is how little each added axis lifts it. At matched edge counts no component's error separates from the twin's for T0 or T1 (all two-sided Holm $p \ge .19$); T1 shifts raw coupling (Table~\ref{tab:raw}) without changing its error---silent in error space, not structurally inert. Under \emph{cross-fitted} twin calibration (edge parameters chosen on the other three classrooms, Appendix~\ref{app:protocol}) T1's modularity error does separate from its twin's ($-0.049$ $[-0.064,-0.032]$, Holm $p{=}.002$, also below ER)---the one verdict of 36 that changes---so T1's silence on modularity is conditional on the in-sample twin; T0 is silent on all six components under both calibrations. For T0 the mean error is twin-equivalent on modularity (LLM$-$twin $-0.004$, 90\% CI $[-0.010, 0.003]$; margin $0.028$), coupling, assortativity, and isolation---three of the four calls hold at a margin half as wide ($0.25$\,SD; coupling to $0.39$\,SD; Appendix~\ref{app:protocol}); degree and clustering are \emph{undetermined} (clustering $-0.013$ $[-0.024,-0.002]$: a nominal advantage that reaches significance only at the sparsest projection of a density sweep and vanishes under the scale-matched twin, $-0.003$; Appendix~\ref{app:protocol}). At the observed-density projection T0's modularity beats ER (0.143 vs.\ 0.184)---but so does the twin's (0.149), and at $m^{*}$ all three coincide (0.136/0.140/0.134). The apparent advantage is not attributable to the policy. The \emph{shuffle twin} (Appendix~\ref{app:protocol}) gives the same verdict on all six components (paired Holm $p \ge .07$).

\textbf{Peer traits make the policy visible---improving one component and degrading most others (T2, T5; P1, P4).} At matched edge counts the policy is detectable on four (T2) or five (T5) of six components. It \emph{improves} clustering: error 0.268 (T2) and 0.161 (T5) against twins at 0.575/0.522 and ER at 0.578/0.545 (Holm $p<.001$; 4/4 classrooms). The improvement is label-permutation-robust---the permuted policy itself beats the twin (T2: $-0.267$, 90\% CI $[-0.289,-0.244]$; T5: $-0.285$ $[-0.313,-0.257]$)---and, unlike the minimal template, popularity under T2/T5 follows persons rather than labels (\S\ref{sec:artifacts}), so we call it person-attributable; it also replicates against the decision-level shuffle twin ($p<.001$). \emph{The mechanism is not homophily.} Selected pairs are \emph{not} more trait-similar than pool expectation ($1.05\times$ vs.\ $1.00\times$); instead, different egos converge on the same trait-attractive alters ($+0.91$\,SD extraverted, $+0.84$ agreeable vs.\ offered)---attraction to status, not the affinity of like for like---building a triangle-rich core (Appendix~\ref{app:anchor}). The same convergence \emph{degrades} degree (KS $+0.10$ (T2), $+0.12$ (T5) above their twins), assortativity ($+0.43$, $+0.38$), isolation ($+0.04$, $+0.02$) and, for T5, modularity ($+0.09$), all Holm $p \le .02$---degradations a ``beats the twin'' criterion would have filed as absence of information. T5 isolates the trade-off (P2, P4): its backbone gives the twin the grid's best degree fit (KS 0.169 vs.\ ER 0.193, observed projection), which the LLM degrades to 0.506 by folding volume onto few partners. Coupling error shows no detectable effect although the raw statistic shifts strongly positive ($+0.42$, $+0.38$; Table~\ref{tab:raw}).

\textbf{Memory looked like the one community-forming policy---until edge counts were matched (T3; P3).} At the observed-density projection, memory produced the program's best modularity (error 0.074 vs.\ twin 0.176; LLM$-$twin $-0.102$, 90\% CI $[-0.115,-0.088]$; the permuted policy also beat the twin). But T3's LLM runs contain 56\% fewer distinct edges than the observed network (max 69\%) while its twin's fall short by 5\%: lock-in re-selects the same partners. At matched edge counts the difference is $+0.008$ $[-0.004, 0.020]$ (Holm $p{=}1$), inside the equivalence margin for the pooled in-vivo estimate, and $+0.011$ $[-0.004, 0.026]$ under seed-wise pairing, which never truncates a run by another seed's sparsity; T3's $m^{*}$ is 31--51\% of $m_{\text{obs}}$, a budget at which even the observed network thinned to $m^{*}$ has modularity error 0.05--0.13 (Appendix~\ref{app:protocol}), so only the LLM--twin difference is read, never the absolute error; on the public datasets no model separates from its twin either, though with 2--5 seeds per cell those are non-detections, not equivalence claims (Table~\ref{tab:openweight}). The community improvement is therefore \emph{not supported after density matching and cannot be read as a policy contribution independent of edge volume}. What memory detectably does is concentrate (degree KS $+0.07$ above the twin, Holm $p<.001$) and lock popularity onto whichever partners were met first: familiarity-driven lock-in rather than reciprocal reinforcement (\S\ref{sec:artifacts}). We withdraw the pre-specified ``genuine communities'' reading (Appendix~\ref{app:predlog}); the audit caught its own false positive.

\textbf{Exposing everything does not help (T4; P4).} The ``all axes'' architecture reproduces T2's profile at matched density---clustering improves (0.361 vs.\ twin 0.569; also beats ER), assortativity degrades---and did not enlarge the set of improved components; T4 has no permutation arm, so its robustness is untested.  Two pre-specified predictions failed informatively (T1, T4); both are absorbed by P2/P4 (Appendix~\ref{app:predlog}).

\textbf{Not one model, not one dataset.} The critical cells were re-run on the two public datasets with three providers (GPT-4o-mini, Claude Haiku 4.5, Gemini 3.6 Flash; per-dataset twin calibration; 240 runs), at the observed-density projection and at matched edge counts (Appendix~\ref{app:anchor}). (i)~\emph{T0 stays silent}: 0 of 36 tests certify; modularity never improves on the twin at matched density (8/8 cells; in one cell, Gemini on dense Knecht, it is \emph{worse} than its twin, Holm $p{=}.048$, two-sided scale-matched check); one candidate (clustering on dense Knecht, 3/4 models, raw $p \le .008$) fails the family and is recorded as undetermined. (ii)~\emph{T2's clustering improvement replicates and survives density matching}: direction 6/6, pooled certification 3/3 providers (Holm $p{=}.0024$), below twin in every closed-model cell at $m^{*}$ (raw $p \le .005$); T5 replicates in 6/6 (certified for GPT-4o-mini). (iii)~\emph{T3 is a density artifact on public data too}: at the observed projection it certifies on sparse s50 (2/3 providers) and reverses on dense Knecht (3/3), but public T3 runs fall 37\% short of $m_{\text{obs}}$ (twins 0\%), and at matched edge counts no model separates from its twin on modularity on either dataset (8/8, raw $p \ge .17$). \emph{Open-weight replication.} To rule out proprietary-API idiosyncrasy, the headline cells were re-run with an open-weight model (Qwen3-VL-32B-Instruct, text-only) served on-premises. \OpenWeightResult{} The finding that apparent structure need not be agent-attributable is not an artifact of closed models.

\section{Results II: Presentation Artifacts}
\label{sec:artifacts}

\textbf{Setup.} Label preference is a property of a \emph{single scoring decision}, not of network dynamics, so a decision-level probe strips the dynamics away: the simulator's prompt (ID-only variant, Appendix~\ref{app:prompts}), a fresh randomized candidate list per decision, exposures controlled by design. 80 cells (25{,}600 decisions; plus three forced-full-scoring controls, Appendix~\ref{app:artifacts}): 5 models (GPT-4o-mini, GPT-5.4-nano, Claude Haiku 4.5, Claude Sonnet 5, Gemini 3.6 Flash) $\times$ 6 label formats (classroom IDs, numerals, letter pairs, 8-char hex, English and romanized Japanese names; gender-balanced, frequency-ranked frozen rosters) $\times$ $L \in \{10,30\}$, plus $L{=}60$ for four formats; 320 decisions per cell in 4 blocks. Statistic: cross-block Spearman consistency of exposure-normalized label popularity vs.\ a protocol-matched Monte-Carlo null ($\rho \approx 0.00$); zero parse failures.

\begin{figure}[t]
\centering
\includegraphics[width=0.46\textwidth]{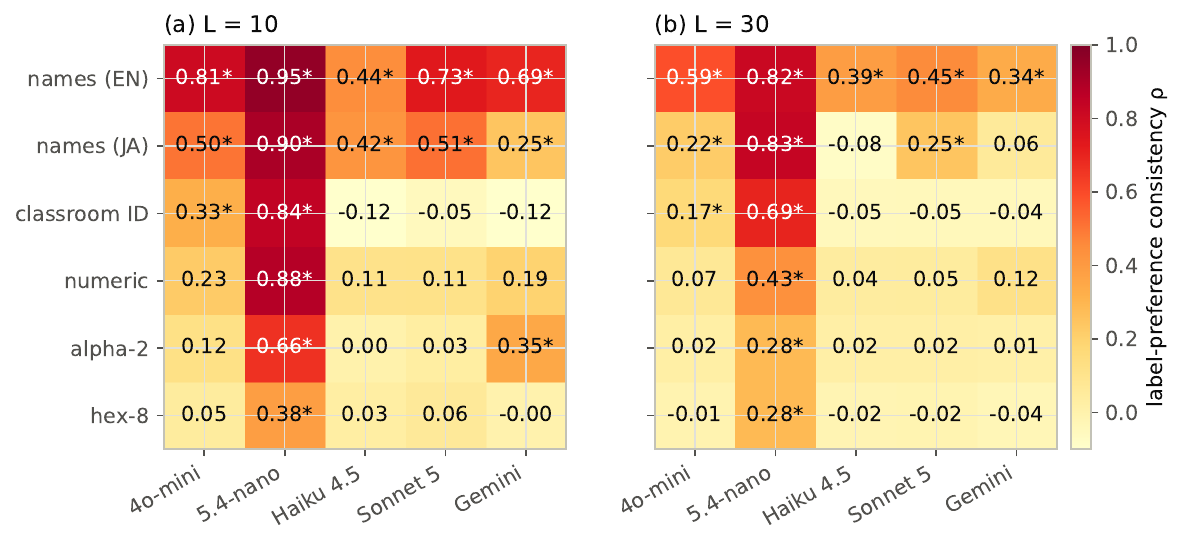}
\caption{\textbf{Surface-form artifacts} (probe). Label-preference consistency $\rho$ by format $\times$ model at (a)~$L{=}10$ and (b)~$L{=}30$ ($*$: Monte-Carlo $p<.01$ vs.\ protocol-matched random null). The gender-associated name effect is in Fig.~\ref{fig:gender} (Appendix~\ref{app:artifacts}).}
\label{fig:surface}
\end{figure}

\textbf{Models prefer labels---worst for human names (Fig.~\ref{fig:surface}).} Label preference follows a semantic gradient: human names $\gg$ structured IDs $\gg$ random alphanumerics. English names reach $\rho = 0.95$ (GPT-5.4-nano, $L{=}10$) and 0.81 (GPT-4o-mini); \emph{every} model shows significant name preference---including Claude Haiku 4.5 ($\rho = 0.44$), which is completely immune on all structured-ID formats ($\rho \approx 0$, replicating its in-vivo behavior). Artifact load is format-dependent: high-entropy hex labels eliminate the preference for four of five models (a practical mitigation) but not for GPT-5.4-nano ($\rho = 0.38$).

\textbf{Name preference is a fairness-relevant failure mode.} In all five models and both rosters, female-associated names are preferred or at parity: point estimates of the female/male chosen-rate ratio are at or above parity in all 20 model$\times$roster$\times L$ cells, with 17/20 95\% bootstrap CIs over names excluding 1, and range from 1.0 after rounding (Claude Haiku 4.5, Japanese names, $L{=}30$; CI 0.92--1.10) to \textbf{8.7} (GPT-5.4-nano, English names, $L{=}30$; CI 5.9--13.1; Appendix~\ref{app:artifacts}, Fig.~\ref{fig:gender}), and commoner names are preferred (frequency-rank correlations $-0.34$ to $-0.71$). The gender-associated coefficient remains positive after adjusting for name frequency and length in all 20 model$\times$roster$\times L$ cells (bootstrap CI excluding zero in 16/20), so it is not a frequency effect in disguise; because rosters are synthetic and names are the only manipulated attribute, this is a \emph{gender-associated name effect}, not a measured effect of gender. Per-name popularity is correlated \emph{across providers} (raw $\rho$ 0.37--0.82; 0.22--0.78 after regressing out gender and frequency): the ecosystem shares a name prior that ensembling will not remove.

\begin{figure}[t]
\centering
\includegraphics[width=0.48\textwidth]{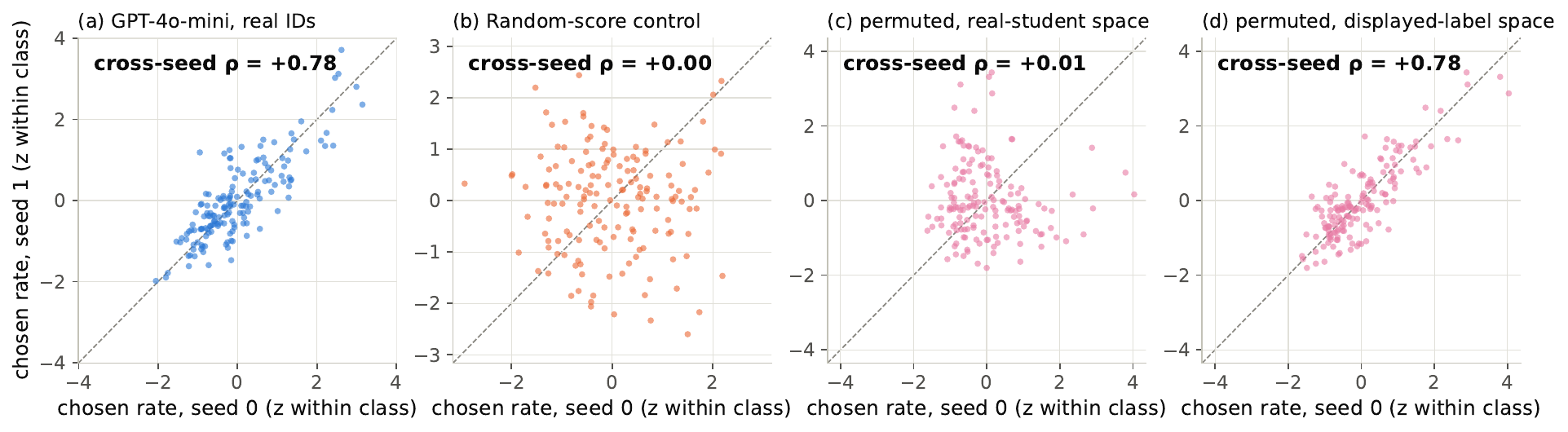}
\caption{\textbf{Labels, not students.} Cross-seed popularity (seeds 0 vs.\ 1, standardized within site; one point per student in a--c, per displayed label in d; $\rho$ = mean Spearman over ten seed pairs $\times$ four classrooms): default policy ($\rho{=}.78$); random twin ($.00$); label-permuted policy in \emph{real-student} space ($.01$) vs.\ \emph{displayed-label} space ($.78$).}
\label{fig:idartifact}
\end{figure}

\textbf{Labels, not students (Fig.~\ref{fig:idartifact}).} Run the simulator with per-run bijective label permutation and compute cross-seed popularity consistency in two spaces. For the minimal template, real-student space collapses ($\rho = 0.01$) while displayed-label space persists at the unpermuted level ($\rho = 0.78$): the preferred \emph{labels} persist, the preferred \emph{students} disappear. For T2 and T5 the pattern inverts: popularity follows \emph{persons} (real-student $\rho = 0.90$, $0.83$; displayed-label $\rho = 0.04$) and tracks the trait the policy converges on (popularity--extraversion $\rho \approx 0.7$), so their clustering gain is attributable to individuals, not to label identity or similarity. Under T3 popularity is consistent in neither space ($\rho \le 0.06$): lock-in on whichever partners were met first (Appendix~\ref{app:artifacts}).

\textbf{Positional bias.} With candidate order randomized per decision, 73.1--100\% of selections in the classroom-ID probe came from the first 10 of 30 positions (random expectation: 33.3\%); the two artifacts dissociate (Haiku: extreme position bias, no ID preference; GPT-5.4: both). The bias lives in \emph{which} candidates a model writes about under a selection budget, not in a score gradient: forced to score every candidate under the base ``sorted by descending score'' instruction, scores fall with position in every model (Spearman $-0.93$ to $-0.15$), but with that clause removed (entries in input order, or in any order) the decline vanishes in four models (three return one constant score for all 30 candidates) and shrinks to $\rho=-0.17$/$-0.22$ for GPT-5.4-nano (Appendix~\ref{app:artifacts})---an instruction-induced pattern the first control would have misread as intrinsic. Randomized here, it only reduces effective choice diversity (P4); unrandomized, it is a direct structural confound.

\section{Results III: ClassNetBench}
\label{sec:bench}

The audit is packaged as \textbf{ClassNetBench}\footnote{\url{\repourl}; public data are fetched from their original host, not redistributed (\texttt{DATA\_TERMS.md}).}: public-data loaders, the planted-mechanism generator, references, twins, the probe, and a one-command runner; no private data required.

\subsection{Does the audit recover known mechanisms?}
\label{sec:mechrec}
An audit paper must audit itself. We instantiate six \emph{ground-truth policies} with oracle access (random; homophily; popularity; triadic closure; reciprocity; memory reinforcement), run each through the identical shell against a held-out run of the same policy, and cross-evaluate all $6\times6$ policy--target pairs (Appendix~\ref{app:bench}). \emph{Specificity is exact}: the random policy certifies nothing, and nothing certifies on the random target. \emph{Sensitivity}: 4/5 pre-specified signatures are recovered; the miss is diagnostic---oracle memory reinforcement expresses as \emph{dyadic persistence} (reciprocity certified), matching the in-vivo finding that memory yields concentration, not community structure (\S\ref{sec:matrix}). Off-diagonal certifications form one equivalence class, \{homophily, popularity, triadic\} on clustering---the classical homophily/transitivity confound \citep{shalizi2011homophily}: the audit recovers mechanism \emph{equivalence classes}, not point identification. Scaling to $n \le 500$ keeps specificity exact and recovers 14/15 non-random signatures (19/20 expected outcomes including the random null; Appendix~\ref{app:bench}).

\section{Discussion}
\label{sec:discussion}

\textbf{Design guidance.} Expose the information whose signature you want; constrain concentration if degree structure matters; compare arms at matched edge counts; and always run the twin and the permutation arm---``our agents formed communities'' and ``our pipeline manufactures communities from any choices'' are one control apart.

\textbf{Implications.} We have measured not sociality itself, but whether observed social structure is attributable to the agent policy rather than to the simulator architecture or presentation artifacts. P1 formalizes one consequence of architecture: no policy, however capable, can condition its choices on information that its decision context does not disclose; the minimal template's silence is that consequence observed. Believability-validated simulators with named agents inherit every artifact documented here---popularity by name association and commonness, choices by list position, structure by accumulation dynamics---a concrete, fairness-relevant failure mode for applications involving minors (on synthetic rosters, not observed harm) and a reason surface-form confounding must be controlled before any entity-level claim.

\textbf{Limitations.} The principles are necessary conditions: detectability makes a component testable, not correct. Sites are few (four classrooms, two public datasets); inference is simulation-level, conditional on the sites. Claims are scoped to \emph{persona-conditioned, network-generating LLM simulators}. The controls are agnostic to \emph{how} the policy is conditioned (prompt personas, activation steering or persona adapters each define a $\pi$ with an identically built twin); by P1, ego-side steering cannot make alter-attribute components identifiable unless alter attributes enter the context. Free-form dialogue agents and dynamic link-formation architectures (feed-mediated follow ties as in OASIS or AgentSociety, \citealp{yang2024oasis,piao2025agentsociety}) change $C$ and $D$; the T0--T5 fidelity evaluation covers only candidate-selection simulators, and such systems need architecture-specific twins (one is tested next). Matched edge counts compare generated arms against the \emph{unchanged} observed network (which arm is closer to the fixed target at equal generated volume, not whether a sparsified observed network would look alike); a very small $m^{*}$ (Table~\ref{tab:mstar}) constrains higher-order structure for every arm, hence the density-sweep, seed-wise-pairing and observed-density checks (Appendix~\ref{app:protocol}). Two analysis choices were made after seeing data and are disclosed as such: the primary comparison moved from the observed-density projection to matched edge counts once the edge-volume deficit appeared (both are reported: Fig.~\ref{fig:matrix} vs.\ Fig.~\ref{fig:matrix_mobs}), and the equivalence margins were fixed after the grid had run (Appendix~\ref{app:protocol}). Each matrix cell uses one workhorse policy (replication covers four); evaluation is cross-sectional. Twins are calibrated to the same structural targets as the evaluation (Appendix~\ref{app:repro}): conservative for improvement claims (the twin, not the policy, is tuned to the target) but not for degradation claims. A leave-one-classroom-out cross-fit of the edge-accumulation parameters (Appendix~\ref{app:protocol}) leaves 35 of 36 in-vivo verdicts and every headline cell unchanged; the exception is T1's modularity, which becomes a detected improvement. Decision-volume parameters (top-$k$, $\theta$, quota) condition the LLM's decisions and cannot be cross-fitted without new inference, so the cross-fit is partial; with four sites it tests whether verdicts survive, not the size of the calibration bias.

\textbf{Exploratory transfer to a dynamic simulator.} We built a platform-matched scripted random twin in OASIS \citep{yang2024oasis}, an independently developed feed-mediated simulator (196 agents, 15 steps, eight paired seeds, follow-only actions), each arm's feed and follow graph evolving independently from a common initial state. At matched edge counts, four raw directed-network statistics differed between the LLM and twin arms: modularity ($-0.025$), clustering ($+0.068$), assortativity ($-0.214$) and isolation ($+0.075$; exact paired sign-flip $p=.0078$ each, Holm $p=.039$ in the pre-specified five-component family); these kept their direction (changes $\le 0.02$) under alternative twin candidate-support rules, whereas trait--degree coupling did not. Because the observational provenance of the reference graph packaged with OASIS could not be verified, this establishes portability of the twin construction and raw structural distinguishability, not real-network fidelity or three-stage attribution (Appendix~\ref{app:oasis}).

\textbf{Conclusion.} We have not said what it is for an LLM agent to behave socially. We have said what an observed structure must survive before it can count as evidence of it: it must differ from what the same machinery produces from chance; it must move the network toward the real one; and it must follow the simulated persons rather than the words that name them. Under the minimal template, nothing survives. Passing the audit earns a simulator the right to be evaluated, not the presumption of validity; we provide the definitions, controls, principles, and benchmark to make that test routine for persona-conditioned, network-generating LLM simulators.

\section*{AI Use Statement}
LLMs are the object of study; this statement concerns generative AI used in producing the paper. Among tasks whose disclosure is commonly required by conference policies, we used generative AI tools to implement methods (code implementation and debugging, under the authors' direction), to assist in the writing of proofs (the write-up of Propositions~1--3, which the authors verified line by line), and to provide feedback on research methodology and experiments (critical feedback on framing and on robustness checks, which the authors then specified and ran). We did not use generative AI tools to generate synthetic data sets, to develop the theoretical model or conceptual framework, to formulate mathematical claims or provide critical ingredients for their proofs, to propose or refine hypotheses, or to clean or reformat data; assisting with translation is not applicable; in the OASIS experiment a generative AI tool performed a blind second coding of 30 agent profiles, reported as an annotation quality check (Appendix~\ref{app:oasis:labels}), which we disclose under support for qualitative analysis. Among tasks with \emph{recommended} disclosure we used generative AI tools to draft and edit parts of the paper for readability, to create and edit software code, and to create scientific figures from scripted data. In the revision that followed peer review, generative AI tools implemented and ran the additional robustness analyses that the authors specified (common-$m^{*}$ Table~\ref{tab:scalematched}, margin sensitivity, density-constrained reference, cross-fitted calibration) and drafted the corresponding manuscript text, including its interpretive sentences, and the responses to reviewers; the authors verified every number against the released outputs and reviewed and take responsibility for every interpretation. Generative AI tools also implemented, ran and analysed the exploratory OASIS transfer (Appendix~\ref{app:oasis}) to the authors' specification, including its pre-registered analysis plan, provenance, statistical and coding audits and sensitivity analyses, and drafted its text and interpretive sentences; the authors specified the design, approved the plan and take responsibility for every interpretation. We have reviewed all AI-assisted work. Reported ClassNetBench results are regenerated by the released scripts; the exploratory OASIS analyses are regenerated by retained experiment scripts and logs, to be released with the published version (Appendix~\ref{app:oasis:limits}). No AI-assisted writing or analysis tool fabricated or manually substituted observed network data or statistical outcomes; simulation outputs and numerical estimates were produced by the documented experimental pipelines. We take responsibility for the final content of this work, including text, claims or artifacts produced with the aid of generative AI.

\section*{Ethics Statement}

This work audits systems proposed for use on data about minors and exposes a fairness-relevant failure mode (name- and position-driven popularity) before deployment; in-vivo data are not distributable and contain no names, rosters are synthetic. Audit tools could be used to overfit simulators to audits; held-out sites and planted mechanisms mitigate this. Informed consent was obtained from all participating students, and the study was approved by the school principal and the student guidance committee.

\section*{Reproducibility Statement}
Code, frozen calibrations, aggregated results, and verbatim prompts: \url{\repourl}; \texttt{reproduce.sh} rebuilds the CPU-only pipeline without private data or API keys.

\bibliography{refs}

@inproceedings{park2023generative,
  title={Generative agents: Interactive simulacra of human behavior},
  author={Park, Joon Sung and O'Brien, Joseph and Cai, Carrie Jun and Morris, Meredith Ringel and Liang, Percy and Bernstein, Michael S},
  booktitle={Proceedings of the 36th Annual ACM Symposium on User Interface Software and Technology (UIST)},
  year={2023}
}

@article{zhang2025simclass,
  title={Simulating classroom education with {LLM}-empowered agents},
  author={Zhang, Zheyuan and others},
  journal={Proceedings of NAACL},
  pages={10364--10379},
  year={2025}
}

@article{lin2026edumirror,
  title={{EduMirror}: Modeling educational social dynamics with value-driven multi-agent simulation},
  author={Lin, Jingzhe and Yu, Hengbin and Zeng, Yongdan and Zhong, Fangwei},
  journal={arXiv preprint arXiv:2606.07948},
  year={2026}
}

@article{gao2023s3,
  title={S$^3$: Social-network simulation system with large language model-empowered agents},
  author={Gao, Chen and others},
  journal={arXiv preprint arXiv:2307.14984},
  year={2023}
}

@article{gao2024survey,
  title={Large language models empowered agent-based modeling and simulation: A survey and perspectives},
  author={Gao, Chen and others},
  journal={Humanities and Social Sciences Communications},
  volume={11},
  number={1259},
  year={2024}
}

@article{tornberg2023simulating,
  title={Simulating social media using large language models to evaluate alternative news feed algorithms},
  author={T{\"o}rnberg, Petter and Valeeva, Diliara and Uitermark, Justus and Bail, Christopher},
  journal={arXiv preprint arXiv:2310.05984},
  year={2023}
}

@article{mou2026individual,
  title={From individual to society: A survey on social simulation driven by large language model-based agents},
  author={Mou, Xinyi and others},
  journal={ACM Computing Surveys},
  year={2026}
}

@article{li2026agents,
  title={{AI} agents alone are not (yet) sufficient for social simulation},
  author={Li, Yiming and Tao, Dacheng},
  journal={arXiv preprint arXiv:2603.00113},
  year={2026}
}

@article{madden2025evaluating,
  title={Evaluating the use of large language models as synthetic social agents in social science research},
  author={Madden, Emma Rose},
  journal={arXiv preprint arXiv:2509.26080},
  year={2025}
}

@article{ye2026stop,
  title={Stop drawing scientific claims from {LLM} social simulations without robustness audits},
  author={Ye, Jinyi and Cao, Lei and Chen, Ding and Ferrara, Emilio},
  journal={arXiv preprint arXiv:2605.18890},
  year={2026}
}

@article{pandey2026reason,
  title={Reason-mediated behavioral models for auditing {LLM} social simulators},
  author={Pandey, Atharva and Jajoo, Gautam},
  journal={arXiv preprint arXiv:2607.24649},
  year={2026}
}

@article{liao2026auditing,
  title={Auditing provenance sensitivity in {LLM} agent action selection},
  author={Liao, Junchi},
  journal={arXiv preprint arXiv:2607.20827},
  year={2026}
}

@inproceedings{scarlatos2026simulated,
  title={Simulated students in tutoring dialogues: Substance or illusion?},
  author={Scarlatos, Alexander and Lee, Jaewook and Woodhead, Simon and Lan, Andrew},
  booktitle={Proceedings of ACL},
  year={2026}
}

@article{yuan2026towards,
  title={Towards valid student simulation with large language models},
  author={Yuan, Zhihao and Xiao, Yunze and Li, Ming and Xuan, Weihao and Tong, Richard and Diab, Mona and Mitchell, Tom},
  journal={arXiv preprint arXiv:2601.05473},
  year={2026}
}

@article{selfhout2010emerging,
  title={Emerging late adolescent friendship networks and {Big Five} personality traits: A social network approach},
  author={Selfhout, Maarten and Burk, William and Branje, Susan and Denissen, Jaap and van Aken, Marcel and Meeus, Wim},
  journal={Journal of Personality},
  volume={78},
  number={2},
  pages={509--538},
  year={2010}
}

@article{feiler2015popularity,
  title={Popularity, similarity, and the network extraversion bias},
  author={Feiler, Daniel C and Kleinbaum, Adam M},
  journal={Psychological Science},
  volume={26},
  number={5},
  pages={593--603},
  year={2015}
}

@article{maslov2002specificity,
  title={Specificity and stability in topology of protein networks},
  author={Maslov, Sergei and Sneppen, Kim},
  journal={Science},
  volume={296},
  pages={910--913},
  year={2002}
}

@article{snijders2010introduction,
  title={Introduction to stochastic actor-based models for network dynamics},
  author={Snijders, Tom AB and van de Bunt, Gerhard G and Steglich, Christian EG},
  journal={Social Networks},
  volume={32},
  number={1},
  pages={44--60},
  year={2010}
}

@article{grimm2005pattern,
  title={Pattern-oriented modeling of agent-based complex systems: Lessons from ecology},
  author={Grimm, Volker and others},
  journal={Science},
  volume={310},
  pages={987--991},
  year={2005}
}

@article{shalizi2011homophily,
  title={Homophily and contagion are generically confounded in observational social network studies},
  author={Shalizi, Cosma Rohilla and Thomas, Andrew C},
  journal={Sociological Methods \& Research},
  volume={40},
  number={2},
  pages={211--239},
  year={2011}
}

@inproceedings{hu2026simbench,
  title={{SimBench}: Benchmarking the Ability of Large Language Models to Simulate Human Behaviors},
  author={Hu, Tiancheng and Baumann, Joachim and Lupo, Lorenzo and Collier, Nigel and Hovy, Dirk and R{\"o}ttger, Paul},
  booktitle={International Conference on Learning Representations (ICLR)},
  year={2026},
  note={arXiv:2510.17516}
}

@phdthesis{knecht2008friendship,
  title={Friendship selection and friends' influence: Dynamics of networks and actor attributes in early adolescence},
  author={Knecht, Andrea},
  school={Utrecht University},
  year={2008}
}

@article{west1995background,
  title={Background rationale and design of the {West of Scotland} 11-16 study},
  author={West, Patrick and Sweeting, Helen},
  journal={MRC Medical Sociology Unit Working Paper},
  number={52},
  year={1995}
}

@article{michell1997girls,
  title={Girls, pecking order and smoking},
  author={Michell, Lynn and Amos, Amanda},
  journal={Social Science \& Medicine},
  volume={44},
  number={12},
  pages={1861--1869},
  year={1997}
}

@article{pearson2000smoke,
  title={Smoke rings: Social network analysis of friendship groups, smoking and drug-taking},
  author={Pearson, Michael and Michell, Lynn},
  journal={Drugs: Education, Prevention and Policy},
  volume={7},
  number={1},
  pages={21--37},
  year={2000}
}

@article{sakunkoo2025name,
  title={Name of Thrones: Evaluating how {LLMs} rank student names, race, and gender in status hierarchies},
  author={Sakunkoo, Annabella and Sakunkoo, Jonathan},
  journal={arXiv preprint arXiv:2504.10797},
  year={2025}
}

@article{bito2025position,
  title={Evaluating position bias in large language model recommendations},
  author={Bito, Ethan and Ren, Yongli and He, Estrid},
  journal={arXiv preprint arXiv:2508.02020},
  year={2025}
}

@article{tomasevic2025operational,
  title={Towards operational validation of {LLM}-agent social simulations: A replicated study of a {Reddit}-like technology forum},
  author={Toma{\v{s}}evi{\'c}, Aleksandar and Cvetkovi{\'c}, Darja and Major, Sara and Maleti{\'c}, Slobodan and An{\dj}elkovi{\'c}, Miroslav and Vrani{\'c}, Ana and Stupovski, Boris and Vudragovi{\'c}, Du{\v{s}}an and Bogojevi{\'c}, Aleksandar and Mitrovi{\'c} Dankulov, Marija},
  journal={arXiv preprint arXiv:2508.21740},
  year={2025}
}

@article{larooij2025validation,
  title={Validation is the central challenge for generative social simulation: A critical review of {LLMs} in agent-based modeling},
  author={Larooij, Maik and T{\"o}rnberg, Petter},
  journal={Artificial Intelligence Review},
  volume={59},
  number={1},
  pages={15},
  year={2025},
  doi={10.1007/s10462-025-11412-6}
}

@article{yang2024oasis,
  title={{OASIS}: Open agent social interaction simulations with one million agents},
  author={Yang, Ziyi and Zhang, Zaibin and Zheng, Zirui and Jiang, Yuxian and Gan, Ziyue and Wang, Zhiyu and Ling, Zijian and Chen, Jinsong and others},
  journal={arXiv preprint arXiv:2411.11581},
  year={2024}
}

@article{piao2025agentsociety,
  title={{AgentSociety}: Large-scale simulation of {LLM}-driven generative agents advances understanding of human behaviors and society},
  author={Piao, Jinghua and Yan, Yuwei and Zhang, Jun and Li, Nian and Yan, Junbo and Lan, Xiaochong and Lu, Zhihong and Zheng, Zhiheng and Wang, Jing Yi and Zhou, Di and others},
  journal={arXiv preprint arXiv:2502.08691},
  year={2025}
}

@article{lakens2017equivalence,
  title={Equivalence tests: A practical primer for t tests, correlations, and meta-analyses},
  author={Lakens, Dani{\"e}l},
  journal={Social Psychological and Personality Science},
  volume={8},
  number={4},
  pages={355--362},
  year={2017}
}

@inproceedings{takami2026rule,
  title={From Rule-Based to {LLM}-Based Agents: A Calibrated Simulation Framework for Classroom Social Networks},
  author={Takami, Kyosuke and Haruno, Masahiko},
  booktitle={Artificial Intelligence in Education (AIED 2026)},
  series={Lecture Notes in Computer Science},
  publisher={Springer Nature Switzerland},
  pages={380--388},
  year={2026},
  doi={10.1007/978-3-032-29760-0_42}
}

@article{erdos1959random,
  title={On random graphs {I}},
  author={Erd\H{o}s, Paul and R\'enyi, Alfr\'ed},
  journal={Publicationes Mathematicae (Debrecen)},
  volume={6},
  pages={290--297},
  year={1959}
}
\bibliographystyle{iclr2027_conference}

\appendix

\section{The In-Vivo Anchor Study}
\label{app:anchor}

\begin{table}[h]
\caption{Mechanism of the clustering gain (T2 policy vs.\ controls): mean trait $z$ of selected minus offered candidates, and ego--alter trait-distance ratio vs.\ uniform-selection expectation.}
\label{tab:mechanism}
\vskip 0.05in
\centering
\footnotesize
\begin{tabular}{@{}lccc@{}}
\toprule
 & trait-aware & default & random \\
\midrule
extraversion $\Delta$ & $+0.91$ & $-0.03$ & $0.00$ \\
agreeableness $\Delta$ & $+0.84$ & $-0.01$ & $0.00$ \\
closeness $\Delta$ & $+0.77$ & $-0.01$ & $-0.01$ \\
friction $\Delta$ & $-0.39$ & $-0.03$ & $+0.01$ \\
\midrule
trait-distance ratio & $1.05$ & $1.00$ & $1.00$ \\
\bottomrule
\end{tabular}
\vskip -0.1in
\end{table}

\textbf{Data and protocol.} Four intact classrooms ($n{=}40$ each; 160 students) with directed friendship nominations and psychometric traits (Big Five and classroom-climate $z$-scores); all participating students provided consent to participate in the study. Raw data are not distributable. Observed networks: density 0.19--0.28, modularity 0.36--0.49, arc reciprocity 0.54--0.68, $r$(extraversion, degree) $\in \{0.54, -0.10, 0.33, 0.22\}$. The simulator is the T0 template (T=20 rounds, empty initial graph, per-classroom calibrated edge parameters; candidate pools of 30). Audited policies: GPT-4o-mini, GPT-5.4-nano/-mini/-full, Claude Haiku 4.5, Claude Sonnet 5, Gemini 3.6 Flash, a trait-aware GPT-4o-mini variant, a rule-based scorer, and the random-score control; 5 seeds $\times$ 4 classrooms each; realized parse-fallback 0\% in every reported run but one (0.13\%); provider-incident-contaminated runs were discarded and re-executed (App.~\ref{app:repro}).

\textbf{Unconditional summary.} \emph{SFI-5} is a descriptive composite reported only here; calibration itself uses the corresponding SFI-6 objective, and neither enters inference. The calibration objective (\texttt{config/sfi\_weights.json}; \texttt{calibrate\_arch.py}, \texttt{calibrate\_bench.py}) is SFI-6, the weighted sum $\mathrm{KS}_{\text{degree}} + |\Delta\,\text{density}| + |\Delta\,\text{modularity}| + |\Delta\, r(\text{extraversion},\text{degree})| + 0.5\,|\Delta\,\text{isolate rate}| + 0.5\,|\Delta\,\text{arc reciprocity}|$ of simulated-minus-observed discrepancies, each on its native scale (KS and rates in $[0,1]$, correlations in $[-1,1]$; no further normalization); lower is better. SFI-5 drops the reciprocity term (weight 0), because the evaluated graphs are undirected union graphs, and is pooled over classrooms. All Stage-1--3 inference is component-wise (\S\ref{sec:framework}; Appendix~\ref{app:protocol}); no composite enters any test. Pooled SFI-5: degree-preserving diagnostic 0.205; trait-logit reference 0.462; ER 0.705; Gemini 3.6 Flash 0.706; \emph{random-score control 0.710}; Claude Sonnet 5 0.735; GPT-5.4-nano 0.751; GPT-5.4 0.766; rule 0.774; Claude Haiku 4.5 0.776; GPT-4o-mini 0.803; GPT-5.4-mini 0.815; trait-aware 1.067. The best LLM variant and the random-score control are indistinguishable; no pairwise difference among the eight LLM variants and the rule baseline survives Holm correction.

\textbf{Conditional component results} (density-conditioned; pooled over classrooms): degree KS --- ER 0.194, all default variants 0.24--0.28 (worse); coupling $|\Delta r|$ --- trait-logit 0.092, generative variants 0.27--0.37 ($\approx$ ER 0.32); clustering --- all default $\approx$ 0.47 ($\approx$ ER 0.45); modularity --- ER 0.184, \emph{all} simulator variants 0.13--0.16 including the rule baseline (0.150) and the random-score control (0.158): the advantage ships with the machinery.

\textbf{Provenance analyses.} (i)~Projection: on unprojected binary union graphs the modularity advantage over density-matched references vanishes ($-0.01$ to $+0.015$); after top-$m$ projection it is $+0.02$--$0.05$. (ii)~Ego-side ablations (remove persona or climate blocks): no significant change. (iii)~ID-only ablation (no trait information at all): identifier-preference consistency persists at 0.65; modularity at random-score level. (iv)~Two-space permutation (Fig.~\ref{fig:idartifact}, main text). (v)~Replay recalibration (App.~\ref{app:replay}): no default variant improves significantly; only trait-aware does ($1.18 \to 0.96$, Holm $p{=}.0009$), remaining last.

\textbf{Trait-aware mechanism.} Conditional $|\Delta r|$ improves to 0.233 and clustering to 0.191 (only generative variant to beat the trait-logit reference on clustering, Holm $p{=}.0006$), while degree KS ($0.24 \to 0.47$) and assortativity ($0.25 \to 0.66$) collapse. Selected pairs are \emph{not} more trait-similar than pool expectation (distance ratio 1.05 vs.\ 1.00 for controls); selected candidates are extraverted ($+0.91$\,SD), agreeable ($+0.84$), high-closeness ($+0.77$), low-friction ($-0.39$): convergent popularity selection.

\begin{table}[t]
\caption{Open-weight replication (Qwen3-VL-32B-Instruct, text-only, served on-premises; two seeds per cell, $0\%$ parse fallback). Left: the observed-density projection ($m_{\text{obs}}$) used in the first analysis. Right: the paper's primary analysis at the cell's common edge count $m^{*}$ ($m^{*}/m_{\text{obs}}$ shown), where the T3 modularity difference disappears. $p_{\text{twin}}$ and $p_{\text{ER}}$ are the one-sided run-level permutation tests used for certification on the public datasets (improvement direction; Appendix~\ref{app:protocol}); with two seeds per arm the exact one-sided floor is $1/6$ (a two-sided test would floor at $1/3$), so $p_{\text{twin}}$ cannot reach $\alpha{=}.05$ and only the ER column (100 replicates) is a proper test. Numbers regenerate from \texttt{openweight\_eval.py} and \texttt{density\_sensitivity\_bench.py}.}
\label{tab:openweight}
\vskip 0.1in
\centering\scriptsize
\begin{tabular}{@{}lll cccc c cccc@{}}
\toprule
 & & & \multicolumn{4}{c}{observed-density projection} & & \multicolumn{4}{c}{matched edge count $m^{*}$} \\
\cmidrule(lr){4-7}\cmidrule(lr){9-12}
Dataset & Arch. & Comp. & LLM & Twin & ER & $p_{\text{ER}}$ & $m^{*}/m_{\text{obs}}$ & LLM & Twin & ER & $p_{\text{twin}}$ \\
\midrule
Knecht (dense, $n{=}23$) & T0 & modularity & 0.092 & 0.056 & 0.061 & 0.992 & 92/92 & 0.092 & 0.056 & 0.058 & 0.83 \\
Knecht (dense, $n{=}23$) & T2 & clustering & 0.147 & 0.289 & 0.281 & 0.000 & 79/92 & 0.158 & 0.370 & 0.332 & 0.17 \\
Knecht (dense, $n{=}23$) & T3 & modularity & 0.134 & 0.044 & 0.061 & 1.000 & 35/92 & 0.134 & 0.175 & 0.157 & 0.17 \\
Glasgow s50 (sparse, $n{=}50$) & T0 & modularity & 0.170 & 0.169 & 0.177 & 0.368 & 74/74 & 0.170 & 0.169 & 0.182 & 0.66 \\
Glasgow s50 (sparse, $n{=}50$) & T2 & clustering & 0.306 & 0.410 & 0.436 & 0.000 & 74/74 & 0.306 & 0.410 & 0.442 & 0.17 \\
Glasgow s50 (sparse, $n{=}50$) & T3 & modularity & 0.121 & 0.169 & 0.177 & 0.001 & 65/74 & 0.123 & 0.134 & 0.133 & 0.32 \\
\bottomrule
\end{tabular}
\end{table}

\section{Pre-Specification Log}
\label{app:predlog}

Predictions were written into the architecture design document before any LLM
run of the grid; the dated results log in the released design document (\texttt{docs/architecture\_comparison\_design.md}) preserves the ordering.

\begin{center}\small
\begin{tabular}{@{}lll@{}}
\toprule
arch & predicted & observed \\
\midrule
T0 & nothing (anchor replication) & as predicted: no detected effect; twin-equivalent on \\
   &                              & modularity, coupling, assortativity, isolation; \\
   &                              & degree and clustering undetermined \\
T1 & degree spread $\uparrow$ & \textbf{miss}: threshold volume under-densifies \\
   &                          & LLM and twin alike (protocol cost; P2) \\
T2 & coupling + clustering,   & clustering improving (robust); coupling directional \\
   & reduced degree damage    & only; degree still broken (P4) \\
T3 & reciprocity/stability;   & modularity improving at $m_{\text{obs}}$ projection, \\
   & possibly genuine communities & survives label permutation, but \textbf{miss}: \\
   &                          & gain vanishes at matched density (56\% edge \\
   &                          & shortfall); memory concentrates, degrades degree \\
T4 & best pure-LLM case & \textbf{miss}: reproduces T2's profile (clustering \\
   &                    & improves, assortativity degrades); no new \\
   &                    & improved component (P4 interference) \\
T5 & degree by construction + & clustering improving; degree degraded by \\
   & coupling via LLM         & LLM concentration (twin KS 0.169 vs.\ \\
   &                          & LLM 0.506) --- sharpened P2/P4 \\
\bottomrule
\end{tabular}
\end{center}

\section{Principles P1--P5: Full Statements and Propositions}

\label{app:props}

We formalize P1--P3 as necessary-condition propositions. Throughout, a
simulation run consists of decision contexts $c_{i,t}$ presented to agents
$i$ at rounds $t=1..T$; a policy $\pi$ maps contexts to selections
$S_{i,t} \subseteq \mathcal{C}_{i,t}$ from the presented candidate set; edge
dynamics $D$ aggregate selections into a graph.

\begin{proposition}[Information impossibility]\label{prop:info}
Suppose the context $c_{i,t}$ contains no candidate attributes, and candidate
presentation is \emph{attribute-exchangeable}: the joint distribution of
contexts is invariant under any permutation of the attribute vectors among
candidates (e.g., candidates appear as labels assigned by a uniformly random
bijection; fixed labels satisfy this only when the policy's choices do not
depend on the label strings themselves---see the Remark below). Then
for every policy $\pi$, selection is conditionally independent of candidate
attributes given the context; hence for any attribute $x$ and any exposure
pattern, $\mathrm{Cov}(x_j, \mathbf{1}[j \in S_{i,t}]) = 0$ in expectation,
so no policy can use candidate attributes in selection under such an
architecture. Consequently, components whose only route to the policy runs
through alter-attribute-dependent choice (attribute assortativity, homophilous
clustering) cannot separate from the twin \emph{through that route}. The
proposition does not exclude effects of the ego's own attributes (which are in
the context) on activity or repeat choices, so ego-attribute--degree coupling
remains expressible and is tested empirically rather than ruled out.
\end{proposition}
\begin{proof}
Under attribute-exchangeability, permuting attributes among candidates leaves
the context distribution---and therefore the selection distribution---
unchanged, while permuting the attribute labels in the covariance. Averaging
over the uniform permutation gives $\mathrm{Cov}(x_j, \mathbf{1}[j\in S]) =
\mathrm{Cov}(x_{\sigma(j)}, \mathbf{1}[j\in S])$ for all $\sigma$, which
forces the covariance to its permutation mean, $0$. Hence selection carries
no information about candidate attributes, and functionals that depend on
candidate attributes only through alter-attribute-dependent choice coincide in
expectation with those of any identity-randomizing policy, in particular
$\tau_A$; functionals routed through the ego's own attributes are not covered.
\end{proof}
\emph{Remark.} With \emph{fixed} (non-random) labels, exchangeability can
fail through the policy's label preferences---this is precisely the artifact
channel of \S\ref{sec:artifacts}, and why Definition~\ref{def:sa} requires
label permutation: it \emph{restores} the exchangeability premise.

\begin{proposition}[Degree--volume constraint]\label{prop:volume}
Suppose $C$ mandates exactly $k$ selections per agent per round and $D$
deduplicates (repeated selection of the same alter increments weight, not
degree). Let $U_i$ be agent $i$'s number of distinct selected alters after
$T$ rounds. Then (i) $U_i \le \min(kT, n-1)$ for every policy; (ii) if agent
$i$'s per-round selection probabilities over alters are time-homogeneous,
$p^i = (p_{i1}, \dots, p_{in})$, and rounds are conditionally independent
given $p^i$, then
$\mathbb{E}[U_i] = \sum_j \big\{1 - (1 - p_{ij})^{T}\big\}$
is Schur-concave in $p^i$: any concentration of the selection distribution
(in the majorization order) weakly decreases $\mathbb{E}[U_i]$, strictly so
away from degenerate coordinates. Consequently a policy can create
out-degree heterogeneity only \emph{downward} --- by concentrating some
agents' choices, which simultaneously removes unique edges --- and
out-degree spread beyond the twin's is purchasable only at the price of
unique-edge mass (the concentration trade-off, P4).
\end{proposition}
\begin{proof}
(i) is immediate. (ii): $f(p) = 1-(1-p)^{T}$ is concave on $[0,1]$; a sum of
a common concave function applied coordinate-wise, $\sum_j f(p_{ij})$, is a
symmetric concave function of $p^i$ and hence Schur-concave. Strictness
follows from strict concavity of $f$ on $(0,1)$ for $T \ge 2$.
\end{proof}

\begin{proposition}[Memory requirement]\label{prop:memory}
Suppose the context $c_{i,t}$ excludes interaction history and its
distribution is measurable with respect to static features only (candidate
presentation is history-independent), and that the policy carries no
persistent state across rounds beyond the supplied context (as for stateless
API calls, the case throughout this paper). Then for every policy the selection
processes across rounds are conditionally independent given static features:
$\Pr(j \in S_{i,t} \mid j \in S_{i,t'},\ \text{static}) = \Pr(j \in S_{i,t}
\mid \text{static})$ for $t' < t$. Hence tie reinforcement beyond the level
induced by static features is impossible, and any community-formation
mechanism defined by conditioning on past ties cannot be expressed by any
policy. The conclusion is deliberately limited to \emph{history-dependent}
mechanisms: communities driven by static features remain expressible, and
``static features'' includes the displayed labels themselves (a policy
preferring same-prefix identifiers forms label communities without memory and
independently of any person attribute). Attribute-exchangeability
(Prop.~\ref{prop:info}) excludes person-attribute communities but not label
communities. Label permutation (Def.~\ref{def:sa}) removes communities tied to
particular label \emph{identities} but not those built on label
\emph{similarity} (shared prefixes), which survive relabeling with changed
membership; excluding them requires the two-space consistency check
(\S\ref{sec:artifacts}). No claim that memoryless modularity gains ``must be
machinery'' follows from this proposition; that is an empirical question
answered cell by cell.
\end{proposition}
\begin{proof}
By the no-persistent-state assumption the policy is a (possibly random) function of the current context alone; if the context's
distribution at $t$ is $\sigma(\text{static})$-measurable and independent of
past selections given static features, so is the selection. Conditional
independence gives the displayed equality; reinforcement functionals that
compare the two sides are therefore at their static-feature baseline.
\end{proof}

P4 and P5 are stated as empirical regularities with mechanism arguments
(P4 follows qualitatively from Prop.~\ref{prop:volume}(ii): the same
concentration parameter governs distinct-partner loss and repeated-pair
closure; P5 is documented in \S\ref{sec:artifacts}).

\section{Audit Protocol: Full Version}
\label{app:protocol}

\textbf{Steps.} (1)~Project every generated arm in a cell to the common edge count $m^{*}$ (observed network unchanged); evaluate components separately---no composite index. (2)~References: conditional Erd\H{o}s--R\'enyi (chance), degree-preserving rewiring (diagnostic only), and a trait-informed dyadic logistic reference (17 parameters: intercept plus $|z_i-z_j|$ and $z_i{+}z_j$ per trait; fitted in-sample as an attribute-signal upper reference). (3)~Run the twin. (4)~Test $\pi$ vs.\ ER and $\pi$ vs.\ twin per component: site-stratified permutation tests (10{,}000 permutations) on pooled means, Holm-corrected within family, with per-site direction consistency reported ($n/4$ sites); inference is explicitly simulation-level, conditional on the observed sites. (5)~Attribution controls: per-run label permutation with statistics computed in \emph{real-entity} and \emph{displayed-label} spaces; the surface-form probe (\S\ref{sec:artifacts}); position-specific selection rates. (6)~Optional mechanism recovery on planted synthetics. (7)~Report matrix + flags; structural claims are licensed only for cells passing both definitions.

\textbf{Calibration fairness.} Every architecture is calibrated by the same procedure on its own random twin (random search, 100 trials $\times$ 3 reps per site; no API): no architecture is tuned on LLM behavior while another is not. Memory architectures make decisions depend on the evolving graph, which breaks replay-based recalibration; twin calibration is the uniform substitute (Appendix~E). The workhorse policy is GPT-4o-mini; the in-vivo anchor study additionally spans eight LLM variants from three providers (Appendix~A). In-vivo grid: $6 \times \{\text{LLM},\text{twin}\} \times 4 \times 5$ seeds $=240$ runs plus a 60-run permutation arm; realized fallback rate 0\% in all grid runs.

\textbf{The random twin, step by step.} Algorithm~\ref{alg:twin} gives the twin as it is implemented (\texttt{src/simulate.py}, \texttt{RandomScoreLLM} in \texttt{src/llm\_agent.py}). Three facts about it matter for reading the audit. (i)~\emph{Everything except the scores is shared with the audited run.} The twin is not a separate generator: it is the same simulator invoked with the API-backed scorer swapped for a random one. At a given seed, round, and ego, the per-decision random stream is the same as the audited run's, so the twin's 30-candidate pool is exactly the pool the LLM would have been shown; the shuffled agent order, the T5 quota schedule, the $p_{\text{new}}$ gate, the weight increments, and the projection to $m^{*}$ are the same code with the same calibrated parameters. Memory annotations (T3, T4) are computed for the twin exactly as for the LLM, but the random scorer never reads them---which is the point: the twin realizes the architecture with an agent that conditions on nothing. (ii)~\emph{Volume is matched, not calibrated.} Under a fixed top-$k$ (T0, T3) or a quota slot (T5) the twin selects exactly as many candidates per decision as the LLM; under a score threshold (T1, T2, T4) the twin does not apply $\theta$ at all but draws its selection count for each decision uniformly from the multiset $\mathcal{K}_\pi$ of per-decision counts logged in that cell's LLM runs (all seeds pooled; zero-selection decisions included), so the twin reproduces the LLM's volume distribution exactly rather than a threshold-induced approximation of it. (iii)~\emph{Score scale.} For threshold architectures the twin's scores are drawn from a frozen empirical sample $\mathcal{S}_\pi$ of the audited model's own scores (20{,}480 scores per closed model, pooled from that model's decisions in the surface-form probe, \S\ref{sec:artifacts}; for the open-weight model, from its own architecture runs), because with Uniform$(0,1)$ scores the top of a 30-candidate pool would always clear $\theta$ and the threshold would bind on one arm only. For fixed-volume architectures the reported twins drew i.i.d.\ Uniform$(0,1)$ scores. Under the \emph{rank} weight rule this is immaterial: the selected set is a uniformly random $k$-subset either way and the score never enters the dynamics. Under the \emph{score} and \emph{rank$\times$score} rules (calibrated in three T0, two T3, and three T5 classroom cells, and in both public T0 and T5 cells) the score enters as the per-selection weight increment, so the twin's increments (top order statistics of 30 uniforms) and the LLM's (its own discrete scale) differ in dispersion. The scale-matched check below re-runs every such cell with $\mathcal{S}_\pi$ scores and finds 17 of 18 verdicts unchanged, every headline verdict among them (the exception is T5's isolation degradation, which is no longer detected). The label-permuted arm is not a twin: it is the LLM itself, run with a fixed permutation of the identifiers shown in the candidate list (statistics then computed in real-entity and displayed-label space).

\begin{algorithm}[t]
\caption{Volume-matched random twin $\tau_A$ for architecture $A=(I,C,D)$, one run at seed $s$. Lines marked $\star$ are byte-identical to the audited run at the same seed; the unmarked lines (the score draw and the resulting selection) are the only difference.}
\label{alg:twin}
\begin{algorithmic}[1]
\REQUIRE roster $V$; rounds $T{=}20$; pool size $P{=}30$; calibrated $\vartheta_A$ (top-$k$, or max volume $k_{\max}$ with threshold $\theta$, or quota $(\mu,\sigma)$ with $k{=}1$ per slot; edge rule $\alpha$, weight rule, rank weights $a_1{\ge}a_2{\ge}\dots$, $p_{\text{new}}$); for threshold architectures the frozen score sample $\mathcal{S}_\pi$ and the cell's logged LLM selection counts $\mathcal{K}_\pi$
\ENSURE weighted undirected graph $G$ (evaluation projects it to the cell's $m^{*}$ strongest edges)
\STATE $\star$ $G \leftarrow \emptyset$; directed history $h \leftarrow 0$
\IF{$A$ is T5} \STATE $\star$ draw budgets $Q_i \sim \mathrm{round}\,\mathrm{LogNormal}(\mu,\sigma)$, clipped to $[1,n{-}1]$, and scatter each agent's $Q_i$ slots over rounds with the seed-derived stream; $k_{it} \leftarrow$ slots of $i$ in round $t$ \ENDIF
\FOR{$t = 1,\dots,T$}
  \STATE $\star$ shuffle the agent order
  \FOR{each ego $i$ (skip if $A$ is T5 and $k_{it}=0$)}
    \STATE $\star$ $r \leftarrow \mathrm{seed}(s,t,i)$; pool $\mathcal{C} \leftarrow$ $P$ candidates sampled from $V\setminus\{i\}$ with stream $r$ (all of $V\setminus\{i\}$ if $n{-}1\le P$)
    \STATE $\star$ if $A$ has memory, annotate each $j\in\mathcal{C}$ with $h_{ij}{+}h_{ji}$ and the reciprocation flag \COMMENT{the LLM reads this; the twin never does}
    \IF{fixed volume (T0, T3, T5)}
      \STATE $\sigma_j \sim \mathrm{Uniform}(0,1)$ i.i.d.\ for $j\in\mathcal{C}$; \quad $k \leftarrow$ top-$k$ (T0, T3) or $k_{it}$ (T5) \COMMENT{reported runs; the scale-matched variant draws $\mathrm{Uniform}(\mathcal{S}_\pi)$ here}
    \ELSE
      \STATE $\sigma_j \sim \mathrm{Uniform}(\mathcal{S}_\pi)$ i.i.d.\ for $j\in\mathcal{C}$; \quad $k \sim \mathrm{Uniform}(\mathcal{K}_\pi)$ \COMMENT{threshold architectures; $\theta$ is \emph{not} applied to the twin}
    \ENDIF
    \STATE selected $(j_1,\dots,j_k) \leftarrow$ the $k$ highest-$\sigma$ candidates in $\mathcal{C}$, in descending $\sigma$ \COMMENT{a uniformly random $k$-subset of the pool}
    \FOR{$\ell = 1,\dots,k$}
      \STATE $\star$ $\Delta \leftarrow \alpha a_\ell$ \textbf{(rank)} $\;\mid\; \alpha\sigma_{j_\ell}$ \textbf{(score)} $\;\mid\; \alpha a_\ell\sigma_{j_\ell}$ \textbf{(rank$\times$score)}, per the calibrated weight rule
      \STATE $\star$ \textbf{if} $\{i,j_\ell\}\notin G$ \textbf{and} a draw from stream $(r,\ell)$ exceeds $p_{\text{new}}$: \textbf{skip} $j_\ell$ \COMMENT{new-edge gate}
      \STATE $\star$ $w_{\{i,j_\ell\}} \leftarrow w_{\{i,j_\ell\}} + \Delta$ (create the edge if absent); $h_{ij_\ell} \leftarrow h_{ij_\ell} + 1$
    \ENDFOR
  \ENDFOR
\ENDFOR
\STATE \textbf{return} $G$
\end{algorithmic}
\end{algorithm}

\textbf{Scale-matched twin check.} We re-ran every fixed-volume twin cell (T0, T3, T5: four classrooms $\times$ five seeds in-vivo, and all 22 public cells) with scores drawn i.i.d.\ from $\mathcal{S}_\pi$ instead of Uniform$(0,1)$---the \emph{scale-matched twin}---holding everything else fixed, and repeated the matched-edge-count tests (\texttt{scale\_matched\_twin.py}; \texttt{scale\_matched\_twin\_tests.csv}, \texttt{scale\_matched\_twin\_bench.csv}). In-vivo, all three arms are projected to one common $m^{*}$ per cell (minimum over LLM, uniform-twin and scale-matched-twin runs; it differs from the main analysis' $m^{*}$ only for T0/C, 99 vs.\ 101 edges), so the U, S and $\Delta_{\text{twin}}$ columns of Table~\ref{tab:scalematched} refer to the same LLM graphs. \emph{In-vivo} (Table~\ref{tab:scalematched}): 17 of 18 architecture$\times$component verdicts are identical under the paper's Holm family. The one change is T5's isolation degradation ($+0.018$, Holm $p{=}.016$), which is no longer detected ($+0.010$, $p{=}.38$); T3's clustering, detected under neither twin, comes closest to changing (S: raw $p{=}.023$, Holm $p{=}.070$). Every headline cell is unchanged: T0 is silent on all six components under both twins (largest $|\Delta|$ $0.051$; Holm $p \ge .23$), T3's modularity is silent ($+0.008$ vs.\ $+0.009$; $p{=}1.0$), and T5's clustering improvement and the T3/T5 degree and T5 modularity/assortativity degradations are detected with the same sign under both. The two twins are themselves indistinguishable except for T5 (modularity, clustering, assortativity; Holm $p \le .044$)---the architecture with top-1 selection and score-based rules in three of four classrooms---where the scale-matched twin is the stricter null: the LLM's assortativity degradation shrinks from $+0.380$ to $+0.246$ and remains detected ($p{<}.001$). T0's in-vivo clustering, coded undetermined, moves toward zero ($-0.013 \to -0.003$; $p{=}.70$). \emph{Public data} (22 cells $\times$ 2 projections $\times$ 6 components $=264$ two-sided tests; Holm within cell): the two twins are distinguishable in 8 of 264 tests (chance expectation 13), and verdicts change in 19---at the same rate in rank-rule cells, where the two twins are identical in law (7/96), as in score-rule cells (12/168), i.e.\ seed noise at $n{=}5$ per arm (raw-$p$ floor $.008$; Holm $\approx .048$). The critical cells are unchanged: no T3 cell shows a modularity improvement at $m^{*}$ under either twin (0/8), and T5's clustering improvement has the same direction in 6/6 cells and the same four detections under both. The T0 clustering candidate on Knecht, recorded undetermined in \S\ref{sec:matrix}, is detected at the floor in one cell under the reported twin (Claude; Holm $p{=}.047$) and in three under the scale-matched twin (GPT-4o-mini and Gemini on Knecht, Gemini on s50; $p{=}.041$--$.047$), while the same component moves toward zero in-vivo; we keep the undetermined coding. The released runner exposes the scale-matched twin (\texttt{twinemp}) for every architecture, and we recommend it whenever the calibrated weight rule is score-based.

\begin{table}[t]
\centering\small
\caption{\textbf{Scale-matched twin check} (in-vivo grid; matched edge counts). Pooled LLM$-$twin component error for the fixed-volume architectures under the reported twin (Uniform$(0,1)$ scores; U) and the scale-matched twin (scores from the model's empirical sample; S), and the difference between the two twins' own errors, $\Delta_{\text{twin}}=\err(\tau_{\text{U}})-\err(\tau_{\text{S}})=$ S$-$U. All three arms of a cell are projected to one common $m^{*}$ (the minimum distinct-edge count over LLM, uniform-twin and scale-matched-twin runs, capped at $m_{\text{obs}}$), so the LLM error is the same number in every column and the identity holds exactly up to rounding. Bold: two-sided site-stratified permutation test, Holm within component family over all six architectures, $p<.05$. $\dagger$: the two twins differ (Holm $p<.05$). Weight rules per classroom A--D: T0 rank/score/rank/rank$\times$score; T3 rank/rank/score/score; T5 rank/score/rank$\times$score/score.}
\label{tab:scalematched}
\setlength{\tabcolsep}{4pt}
\begin{tabular}{@{}l rrr rrr rrr@{}}
\toprule
 & \multicolumn{3}{c}{T0} & \multicolumn{3}{c}{T3} & \multicolumn{3}{c}{T5} \\
\cmidrule(lr){2-4}\cmidrule(lr){5-7}\cmidrule(lr){8-10}
Component & U & S & $\Delta_{\text{twin}}$ & U & S & $\Delta_{\text{twin}}$ & U & S & $\Delta_{\text{twin}}$ \\
\midrule
degree KS & $-0.005$ & $-0.006$ & $-0.001$ & $\mathbf{+0.071}$ & $\mathbf{+0.086}$ & $+0.015$ & $\mathbf{+0.115}$ & $\mathbf{+0.111}$ & $-0.004$ \\
modularity & $-0.004$ & $-0.002$ & $+0.002$ & $+0.008$ & $+0.009$ & $+0.001$ & $\mathbf{+0.090}$ & $\mathbf{+0.073}$ & $-0.018$$^{\dagger}$ \\
coupling & $+0.051$ & $+0.039$ & $-0.012$ & $-0.067$ & $-0.040$ & $+0.027$ & $-0.050$ & $-0.063$ & $-0.013$ \\
clustering & $-0.013$ & $-0.003$ & $+0.010$ & $+0.015$ & $+0.029$ & $+0.014$ & $\mathbf{-0.362}$ & $\mathbf{-0.322}$ & $+0.040$$^{\dagger}$ \\
assortativity & $+0.004$ & $-0.017$ & $-0.020$ & $-0.003$ & $+0.038$ & $+0.041$ & $\mathbf{+0.380}$ & $\mathbf{+0.246}$ & $-0.133$$^{\dagger}$ \\
isolation & $+0.000$ & $-0.000$ & $-0.000$ & $-0.005$ & $-0.013$ & $-0.007$ & $\mathbf{+0.018}$ & $+0.010$ & $-0.007$ \\
\bottomrule
\end{tabular}
\end{table}

\begin{figure}[h]
\centering
\includegraphics[width=0.72\textwidth]{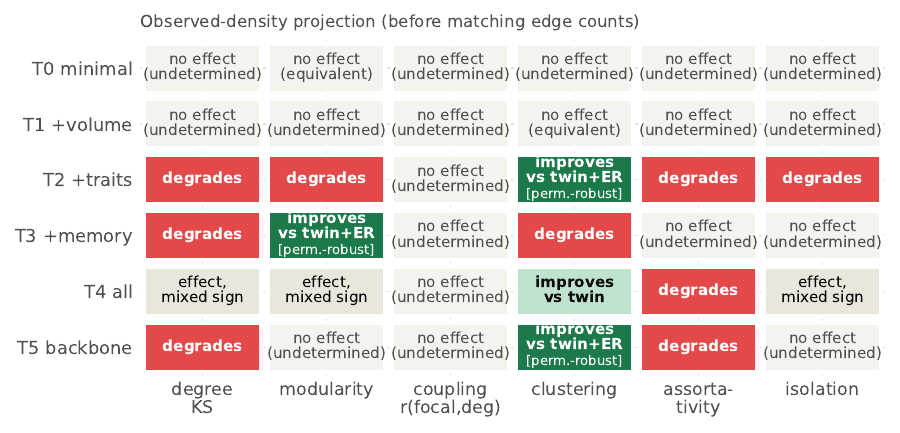}
\caption{\textbf{Before density matching}: the same three-stage matrix at the observed-density projection ($m_{\text{obs}}$), i.e.\ what an audit that does not match edge counts would conclude. The T3 modularity cell reads ``improves, perm.-robust''; it is a density artifact (Table~\ref{tab:shortfall}).}
\label{fig:matrix_mobs}
\end{figure}

\textbf{Density conditioning and its failure mode.} Each simulated weighted graph is projected onto its $m_{\text{obs}}$ strongest edges, ties broken deterministically by (weight desc, source, target). The projection conditions on observed density \emph{only if} a run has at least $m_{\text{obs}}$ distinct edges; runs with fewer keep all their edges and the shortfall is recorded. This matters: LLM policies concentrate their choices on few partners, so their runs fall short far more often than their twins (Table~\ref{tab:shortfall}; T1--T5 LLM runs miss 35--56\% of $m_{\text{obs}}$ in every run, while T3/T5 twins miss 5--7\%). An LLM-vs-twin contrast at the $m_{\text{obs}}$ projection is therefore partly a contrast at unequal density. We therefore evaluate every cell at a common edge count $m^{*}$, defined per (architecture, site) as $m^{*}=\min\{m_{\text{obs}},\ \min_{\text{LLM and twin runs}} \#\text{distinct edges}\}$; the label-permuted arm is projected to the same $m^{*}$ but does not enter the minimum, conditional ER is re-sampled at $m^{*}$, and the observed network is unchanged (errors remain distances to the observed statistics). The realized $m^{*}$ per architecture $\times$ site is listed in Table~\ref{tab:mstar}. This density-matched evaluation is the paper's primary analysis (Fig.~\ref{fig:matrix}); the observed-density projection is retained as Fig.~\ref{fig:matrix_mobs} to show what an audit that does not match density would have concluded. The matched-density evaluation (Table~\ref{tab:shortfall}, right; Fig.~\ref{fig:matrix}) preserves the T2/T5 clustering improvements, the T2/T5 degree and assortativity degradations, and the absence of detected effects for T0/T1, but \emph{removes} the T3 memory$\to$modularity improvement ($-0.102$ $[-0.115,-0.088]$ at $m_{\text{obs}}$ vs.\ $+0.008$ $[-0.004,0.020]$ at $m^{*}$): at equal density the memory policy's graphs are not more community-like than its twin's. The projection's own structural contribution is measured by the union-graph comparison (App.~\ref{app:anchor}).

\begin{figure}[h]
\centering
\includegraphics[width=\textwidth]{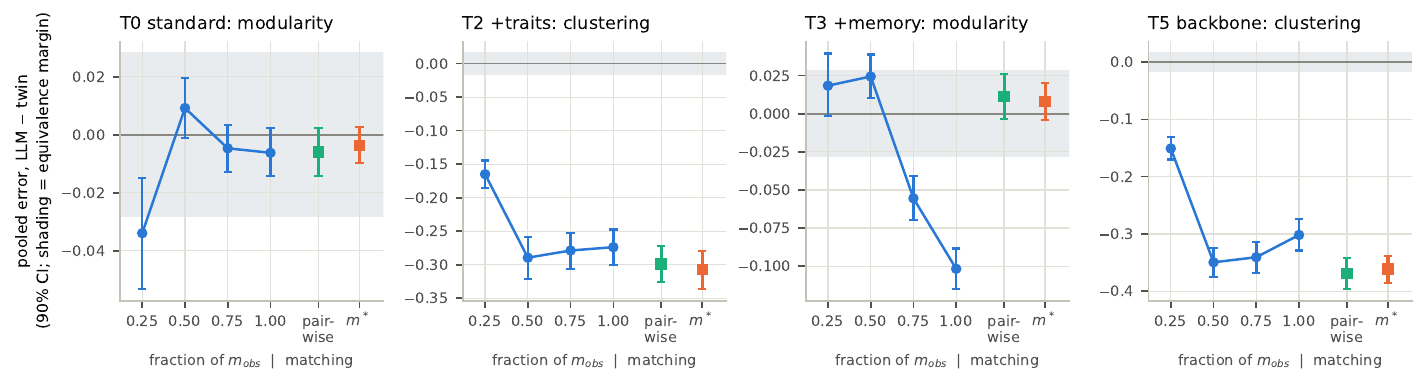}
\caption{\textbf{Density sensitivity of the headline cells} (in-vivo grid). Pooled LLM$-$twin error with 90\% site-stratified bootstrap CI when every run is projected to a fraction $f$ of $m_{\text{obs}}$ ($f=1$: observed-density projection), under seed-wise pairwise matching, and at the cell minimum $m^{*}$ (primary). Shading: the equivalence margin $\Delta_\varphi$. T2/T5 clustering improvements hold everywhere; T3's modularity gain exists only at $f\ge0.75$, where all LLM runs are short of $f\,m_{\text{obs}}$; T0 modularity never separates.}
\label{fig:sweep}
\end{figure}

\textbf{Density sensitivity of the headline verdicts.} Because $m^{*}$ is set by the sparsest run in a cell (Table~\ref{tab:mstar}; e.g.\ 19 of 175 edges for T1/B), we re-evaluated LLM vs.\ twin under two alternatives (Fig.~\ref{fig:sweep}; \texttt{density\_sweep.csv}): a \emph{fraction sweep}, projecting every run to $f\,m_{\text{obs}}$ for $f\in\{0.25,0.5,0.75,1\}$ (a run with fewer distinct edges keeps all of them; the share of such runs is recorded), and \emph{seed-wise pairing}, projecting each LLM run and its same-seed twin to their common minimum, so that no run is cut by another seed's sparsity. The verdicts are stable. T2 and T5 clustering improve at every level and under pairing (differences $-0.15$ to $-0.37$; Holm $p<.001$; 4/4 sites). T3's modularity ``gain'' appears only at $f\ge0.75$---exactly where 100\% of LLM runs fall short of $f\,m_{\text{obs}}$ while twins do not ($-0.055$, $-0.102$); wherever densities are actually matched ($f\le0.5$; pairing $+0.011$ $[-0.004,0.026]$; $m^{*}$) there is no improvement (Holm $p\ge.09$; at $f=0.5$ the sign reverses). T0 modularity is silent at every level (Holm $p\ge.06$, and $\ge.74$ from $f=0.5$ upward; pairing $-0.006$ $[-0.014,0.002]$). One caveat: T0's clustering, coded undetermined at $m^{*}$, reaches Holm $p=.013$ at the sparsest level ($f=0.25$, $\approx44$ edges on 40 nodes; $-0.033$, 4/4)---a small advantage visible only where the projected graph is highly fragmented; we keep the undetermined coding and report it here.

\textbf{Density-constrained reference.} To show the scale of error that the edge budget alone imposes, we thinned the \emph{observed} network itself to each cell's $m^{*}$ by uniform random edge deletion (200 draws) and scored it against the full observed network (Table~\ref{tab:thinned}). At T3's $m^{*}$ (31--51\% of $m_{\text{obs}}$) the thinned real network has modularity error 0.05--0.13 and clustering error 0.36--0.55; at T0's (64--98\%) 0.00--0.05 and 0.02--0.27. This is a reference for reading absolute errors at $m^{*}$, not a lower bound (a random subgraph is not the best subgraph at that edge count): absolute errors at small $m^{*}$ measure the budget as much as the arm, which is why every verdict is a within-cell LLM--twin difference at one $m^{*}$ and absolute errors are never compared across cells.

\begin{table}[t]
\caption{\textbf{Density-constrained reference.} The observed network thinned by uniform random edge deletion to the cell's $m^{*}$ (200 draws), scored against the full observed network: $m^{*}$ (fraction of $m_{\text{obs}}$): mean modularity error / mean clustering error. A reference for the scale of error the edge budget alone imposes, not a lower bound on achievable error. Full components in \texttt{observed\_downsample\_reference.csv}.}
\label{tab:thinned}
\vskip 0.05in
\centering\footnotesize
\begin{tabular}{@{}lllll@{}}
\toprule
Arch. & A ($m_{\text{obs}}{=}216$) & B (175) & C (146) & D (163) \\
\midrule
T0 & 211 (0.98): 0.00/0.02 & 161 (0.92): 0.02/0.05 & 99 (0.68): 0.03/0.23 & 104 (0.64): 0.05/0.27 \\
T1 & 101 (0.47): 0.04/0.43 & 19 (0.11): 0.33/0.65 & 95 (0.65): 0.03/0.25 & 56 (0.34): 0.13/0.51 \\
T2 & 81 (0.38): 0.06/0.50 & 112 (0.64): 0.05/0.26 & 31 (0.21): 0.16/0.58 & 100 (0.61): 0.06/0.29 \\
T3 & 67 (0.31): 0.09/0.55 & 58 (0.33): 0.13/0.50 & 75 (0.51): 0.05/0.36 & 85 (0.52): 0.07/0.37 \\
T4 & 177 (0.82): 0.01/0.14 & 45 (0.26): 0.17/0.56 & 98 (0.67): 0.03/0.24 & 32 (0.20): 0.24/0.61 \\
T5 & 138 (0.64): 0.02/0.29 & 108 (0.62): 0.05/0.27 & 84 (0.58): 0.04/0.31 & 83 (0.51): 0.07/0.38 \\
\bottomrule
\end{tabular}
\end{table}

\textbf{Cross-fitted twin calibration.} The twin is calibrated on the same observed classroom that evaluation uses---conservative for improvement claims, not for degradation claims. To test whether the verdicts depend on this, we re-chose the twin's edge-accumulation parameters ($\alpha$, $p_{\text{new}}$, weight rule, rank weights) for each classroom by the identical random search (100 trials $\times$ 3 reps, SFI-6) but with the loss averaged over the \emph{other three} classrooms, so the held-out classroom's network enters the search nowhere (\texttt{crossfit\_calibration.py}). The decision-volume parameters (top-$k$; $\theta$ for T1/T2/T4; the quota for T5) stay at their in-sample values because they condition the LLM's logged decisions (prompt-embedded $k$; only above-threshold items are logged); the cross-fit is therefore partial. The twin is re-run with the cross-fitted parameters (5 seeds). For the history-free architectures T0, T1, T2, T5 the LLM run is replayed under the same parameters---its logged decisions are invariant to the edge dynamics, verified by reproducing every reported LLM graph exactly from its log under the in-sample parameters (80/80)---so both arms are cross-fitted; T3/T4 cannot be replayed and are twin-only sensitivities. Each pair is projected to its own $m^{*}$. Results (Table~\ref{tab:crossfit}): 35 of 36 verdicts are unchanged and the sign of LLM$-$twin in 31 of 36 (the five sign changes are non-detected T0/T1/T3 cells whose in-sample estimates lie within $\pm0.006$ of zero). T0 remains silent on all six components; T2/T5 clustering improvements (also below ER), the T2/T3/T5 degree, T2/T4/T5 assortativity and isolation degradations, and T3's modularity non-detection ($+0.013$ $[-0.000,0.025]$) all persist. The one change is T1's modularity: $-0.016$ $[-0.040,0.007]$ in-sample becomes $-0.049$ $[-0.064,-0.032]$ (Holm $p{=}.002$, below ER), a detected improvement; the T1 heading in \S\ref{sec:matrix} is qualified accordingly. The two twins' own errors never differ after Holm correction (smallest $p{=}.33$), and the cross-fitted twin's fit to the held-out classroom is worse than the in-sample twin's in 16 of 24 cells (SFI-6 mean $0.84 \to 0.90$), the expected price of not tuning on the target. With four sites the check tests whether verdicts survive, not the size of the calibration bias.

\begin{table}[t]
\caption{\textbf{Cross-fitted twin calibration.} Pooled LLM$-$twin error at matched edge counts, in-sample twin / cross-fitted twin (edge parameters chosen on the other three classrooms). For T0, T1, T2, T5 the LLM run is replayed under the cross-fitted parameters; for T3, T4 (history-conditioned, not replayable) the reported LLM run is compared with the cross-fitted twin. Bold: two-sided site-stratified permutation, Holm within component over six architectures, $p<.05$. The one verdict that changes is T1 modularity. Full statistics in \texttt{crossfit\_tests.csv}.}
\label{tab:crossfit}
\vskip 0.05in
\centering\scriptsize
\setlength{\tabcolsep}{3pt}
\begin{tabular}{@{}lllllll@{}}
\toprule
Component & T0 & T1 & T2 & T3 & T4 & T5 \\
\midrule
degree KS & $-0.005$/$+0.000$ & $-0.014$/$-0.009$ & $\mathbf{+0.104}$/$\mathbf{+0.079}$ & $\mathbf{+0.071}$/$\mathbf{+0.070}$ & $+0.036$/$+0.031$ & $\mathbf{+0.115}$/$\mathbf{+0.138}$ \\
modularity & $-0.004$/$-0.000$ & $-0.016$/$\mathbf{-0.049}$ & $+0.035$/$+0.028$ & $+0.008$/$+0.013$ & $-0.056$/$-0.050$ & $\mathbf{+0.090}$/$\mathbf{+0.086}$ \\
coupling & $+0.051$/$+0.045$ & $+0.006$/$-0.018$ & $-0.075$/$-0.088$ & $-0.067$/$-0.038$ & $-0.100$/$-0.075$ & $-0.050$/$-0.098$ \\
clustering & $-0.013$/$-0.003$ & $-0.009$/$-0.011$ & $\mathbf{-0.307}$/$\mathbf{-0.243}$ & $+0.015$/$+0.012$ & $\mathbf{-0.208}$/$\mathbf{-0.223}$ & $\mathbf{-0.362}$/$\mathbf{-0.346}$ \\
assortativity & $+0.004$/$-0.003$ & $+0.006$/$-0.012$ & $\mathbf{+0.425}$/$\mathbf{+0.425}$ & $-0.003$/$+0.031$ & $\mathbf{+0.449}$/$\mathbf{+0.419}$ & $\mathbf{+0.380}$/$\mathbf{+0.308}$ \\
isolation & $+0.000$/$+0.000$ & $+0.019$/$+0.020$ & $\mathbf{+0.037}$/$\mathbf{+0.050}$ & $-0.005$/$-0.007$ & $\mathbf{+0.060}$/$\mathbf{+0.062}$ & $\mathbf{+0.018}$/$\mathbf{+0.025}$ \\
\bottomrule
\end{tabular}
\end{table}

\begin{table}[h]
\caption{Edge shortfall and density-matched re-test (in-vivo grid). Shortfall = fraction of $m_{\text{obs}}$ missing when a run has fewer distinct edges than the observed network (mean (max) over 20 runs). Right: stage-1/2 coding at the common count $m^{*}$ (Table~\ref{tab:mstar}; Fig.~\ref{fig:matrix} adds the equivalence and permutation stages). Codes: 0 no detected effect; $+$/$++$ improving vs.\ twin (/and ER); $-$ degrading; $\pm$ detected, inconsistent sign.}
\label{tab:shortfall}
\vskip 0.05in
\centering\footnotesize
\begin{tabular}{@{}l ccc cccccc@{}}
\toprule
 & \multicolumn{3}{c}{shortfall, mean (max)} & \multicolumn{6}{c}{density-matched coding at $m^{*}$} \\
\cmidrule(lr){2-4}\cmidrule(lr){5-10}
Arch. & LLM & twin & perm.\ LLM & degree & modularity & coupling & clustering & assort. & isolation \\
\midrule
T0 & 0.15 (0.36) & 0.15 (0.36) & -- & 0 & 0 & 0 & 0 & 0 & 0 \\
T1 & 0.54 (0.85) & 0.54 (0.89) & -- & 0 & 0 & 0 & 0 & 0 & 0 \\
T2 & 0.47 (0.79) & 0.36 (0.70) & 0.46 (0.72) & - & 0 & 0 & ++ & - & - \\
T3 & 0.56 (0.69) & 0.05 (0.19) & 0.55 (0.68) & - & 0 & 0 & 0 & 0 & 0 \\
T4 & 0.47 (0.80) & 0.37 (0.80) & -- & 0 & 0 & 0 & ++ & - & $\pm$ \\
T5 & 0.35 (0.49) & 0.07 (0.26) & 0.30 (0.43) & - & - & 0 & ++ & - & - \\
\bottomrule
\end{tabular}
\end{table}

\textbf{References.} Conditional ER: $G(n, m_{\text{obs}})$. Degree-preserving: double edge swaps ($10m$ swaps). Trait-logit: dyadic logistic with intercept + $\{|z_i-z_j|,\ z_i+z_j\}$ per trait (ridge $\lambda{=}10^{-3}$, IRLS), sampled at exactly $m_{\text{obs}}$ dyads via Efraimidis--Spirakis weighted sampling without replacement. 100 replicates per site unless noted.

\textbf{Twins.} Protocol, dynamics, candidate pools, and calibrated parameters identical to the audited run (Algorithm~\ref{alg:twin}). Threshold architectures (T1, T2, T4): scores i.i.d.\ from the audited model's frozen empirical score sample, per-decision selection counts drawn from the audited runs' logged counts. Fixed-volume architectures (T0, T3, T5): Uniform$(0,1)$ scores, volume identical by construction; the scale-matched variant above draws from the empirical sample instead.

\textbf{Terminology.} Definition~\ref{def:pi} is deliberately operational and null-relative: it tests \emph{distinguishability from the architecture-matched random policy}, not identifiability in the classical sense ($P_{\theta_1}{=}P_{\theta_2} \Rightarrow \theta_1{=}\theta_2$ over a parameter space); two classically non-identifiable policies may both separate from $\tau_A$. Failure to separate shows only the absence of a detectable policy signal relative to this null; separation is neither sufficient for nor equivalent to classical identifiability. Propositions~\ref{prop:info}--\ref{prop:memory} (Appendix~\ref{app:props}) carry the architecture-level impossibility claims; \S\ref{sec:mechrec} validates the test on planted ground truth. Equivalence margins are substantive (half the between-classroom SD of the observed statistic) and disclosed in Appendix~\ref{app:protocol}, with \citet{lakens2017equivalence} as the reference standard.

\textbf{Equivalence margins.} Following \citet{lakens2017equivalence}, non-detection becomes a bounded claim only through a declared smallest effect of interest. Ours is substantive: half the between-classroom standard deviation of the observed statistic, $\Delta_\varphi=\tfrac12\,\mathrm{SD}_{\text{sites}}(\varphi_{\text{obs}})$---a policy effect smaller than half the amount by which real classrooms differ from one another is negligible for the audit's purpose (modularity $0.028$, clustering $0.015$, assortativity $0.16$, coupling $0.13$, isolation $0.007$). Degree KS has no observed statistic and is never called equivalent. We disclose that this margin was fixed after the observed-density analysis, when a machinery-relative margin ($\tfrac12|\err(\mathrm{ER})-\err(\tau_A)|$) proved degenerate at matched edge counts (ER and twin nearly coincide there); that margin and a $0.5\,\mathrm{SD}$ margin are reported for every cell (Appendix~\ref{app:protocol}), and every equivalence claim reads ``equivalent mean error within $\Delta_\varphi$,'' never ``equivalent networks.''

\textbf{Margin sensitivity.} Because $\Delta_\varphi$ is estimated from four sites, we recomputed the coding of every non-detected cell under margins of $0.25$, $0.5$ (declared), $0.75$ and $1.0\,\mathrm{SD}_{\text{sites}}$ (\texttt{margin\_sensitivity.csv}). For T0, modularity, assortativity and isolation stay equivalent down to $0.25$\,SD (their 90\% CIs require only $0.17$, $0.11$ and $0.17$\,SD); coupling is equivalent from $0.39$\,SD upward; degree (no observed SD) and clustering remain undetermined up to $0.79$\,SD. For T1, coupling and assortativity are equivalent at every margin, modularity from $0.71$\,SD, while clustering and isolation stay undetermined below $0.78$ and $2.5$\,SD. Margins do not enter the permutation tests, so no non-detection becomes a detection or vice versa; ``undetermined'' means that neither an effect nor equivalence was established.

\begin{table}[h]
\caption{Raw-statistic check at matched edge counts: pooled LLM$-$twin difference of the signed component \emph{value} (not the error), two-sided site-stratified permutation test; $^{*}$ $p<.05$ uncorrected, $^{**}$ Holm-corrected $p<.05$ within the component family. Degree KS is a distance and has no signed counterpart. Non-detection on the \emph{error} does not imply the \emph{structure} is unchanged: trait--position coupling shows no detectable effect on error for any architecture (Fig.~\ref{fig:matrix}), yet its raw value shifts under T1, T2, T4, T5 (Holm-corrected), and raw modularity shifts under T2 and T4 whose modularity \emph{error} is undetermined---the policy moves the statistic away from the observed value in some sites and toward it in others, so the absolute error does not separate. Stage~1 therefore reads ``effect on the evaluated error,'' as in Def.~\ref{def:pi}. From \texttt{density\_raw\_tests.csv}.}
\label{tab:raw}
\vskip 0.05in
\centering\footnotesize
\begin{tabular}{@{}lcccccc@{}}
\toprule
Component (raw value) & T0 & T1 & T2 & T3 & T4 & T5 \\
\midrule
modularity & +0.004 & -0.029 & -0.115$^{**}$ & +0.010 & -0.136$^{**}$ & -0.091$^{**}$ \\
coupling $r$(focal, deg) & -0.027 & +0.149$^{**}$ & +0.424$^{**}$ & +0.047 & +0.483$^{**}$ & +0.384$^{**}$ \\
clustering & +0.013 & +0.009 & +0.307$^{**}$ & -0.015 & +0.208$^{**}$ & +0.362$^{**}$ \\
degree assortativity & -0.037 & -0.041 & -0.486$^{**}$ & -0.012 & -0.509$^{**}$ & -0.401$^{**}$ \\
isolation & +0.000 & +0.011 & +0.043$^{**}$ & -0.013$^{*}$ & +0.065$^{**}$ & +0.022$^{**}$ \\
\bottomrule
\end{tabular}
\end{table}

\textbf{Decision-level shuffle twin.} A stronger null built from the LLM's own logs: for every logged decision (round $t$, ego $i$) we keep its candidate pool (replayed exactly from the seeded sampler), its selection count, and its score vector in rank order, and re-assign the scored slots to a uniformly random subset of the pool; edge dynamics are then replayed with the cell's calibrated parameters (replay of the unshuffled logs reproduces the original evaluation to $10^{-16}$). This preserves per-agent, per-round, per-decision score distributions and volumes exactly and destroys only the score-to-identity mapping. It is valid only for architectures whose decisions do not depend on the evolving graph (T0, T1, T2, T5); for memory architectures (T3, T4) the logged decisions are conditional on the graph the LLM itself produced, so a shuffled replay would not be a sample from any well-defined policy, and the i.i.d.\ twin remains the null. Three shuffles are drawn per LLM run; because they share that run's logs they are not independent replicates, and because each shuffle-average is built from one LLM run, the two arms are \emph{paired}. We therefore average the three shuffles to one value per original run and test the per-run paired difference $d = \err(\text{LLM}) - \overline{\err}(\text{shuffle})$ with a site-stratified sign-flip permutation test (10{,}000 flips; statistic: mean over sites of the per-site mean difference; Holm within component family); the unpaired stratified test is reported alongside. Results (\texttt{shuffle\_twin\_tests.csv}): T0/T1 show no detectable effect on any component (paired Holm $p \ge .07$; smallest for T1 coupling); T2/T5 clustering improvements and degree/assortativity degradations replicate (paired $p<.001$).

\textbf{Statistics.} Multi-site: site-stratified permutation (10{,}000) on the pooled mean of per-site means; single-site: run-level permutation (5{,}000--10{,}000). Holm within each declared family. Sidedness: the in-vivo Stage-1 tests (Def.~\ref{def:pi}), the raw-value tests (Table~\ref{tab:raw}) and the scale-matched checks are two-sided; the public-dataset \emph{certification} tests (closed-model replication and the open-weight run; \texttt{bench\_arch\_eval.py}, \texttt{openweight\_eval.py}) are one-sided in the improvement direction, because certification asks whether the LLM error lies below both the twin's and ER's. A one-sided non-detection is therefore silent about degradation; the one public cell reported as worse than its twin comes from the two-sided scale-matched check. Effect sizes: within-site Cliff's $\delta$; per-site direction consistency $n/N_{\text{sites}}$ reported beside every $p$. Probe statistics are tested against protocol-matched Monte-Carlo random nulls (1{,}000 simulations of the identical decision/exposure structure). Bootstrap CIs: 2{,}000--10{,}000 resamples. All inference is simulation-level, conditional on the observed sites. PYTHONHASHSEED pinned; all seeds in the repository.

\begin{table}[h]
\caption{Common edge count $m^{*}$ per architecture $\times$ classroom (observed $m_{\text{obs}}$: A 216, B 175, C 146, D 163). $m^{*}=\min\{m_{\text{obs}},\ \min_{\text{LLM, twin runs}}\#\text{distinct edges}\}$; the permuted arm is projected to the same $m^{*}$ but does not enter the minimum.}
\label{tab:mstar}
\vskip 0.05in
\centering\footnotesize
\begin{tabular}{@{}lcccc@{}}
\toprule
Arch. & A & B & C & D \\
\midrule
T0 & 211 & 161 & 99 & 104 \\
T1 & 101 & 19 & 95 & 56 \\
T2 & 81 & 112 & 31 & 100 \\
T3 & 67 & 58 & 75 & 85 \\
T4 & 177 & 45 & 98 & 32 \\
T5 & 138 & 108 & 84 & 83 \\
\bottomrule
\end{tabular}
\end{table}

\subsection{Exploratory transfer to OASIS: an independently developed dynamic simulator}
\label{app:oasis}

This subsection reports an exploratory check of whether the twin construction ports to a simulator whose architecture differs from T0--T5 in all three of $I$, $C$ and $D$: OASIS \citep{yang2024oasis}, in which agents act on a recommender-driven feed and the follow graph they build feeds back into what they see. Every result here is \emph{twin-relative distinguishability of raw directed-network statistics}; none is a fidelity evaluation, and none enters the three-stage matrix (Fig.~\ref{fig:matrix}), because no observed network for these agents could be verified (\S\ref{app:oasis:limits}).

\subsubsection{Experimental setup}
\textbf{Platform and scope.} \texttt{camel-oasis} 0.2.6 (\texttt{camel-ai} 0.2.90), Twitter-type platform, unmodified; random recommender (five recommended posts per refresh) plus up to three posts from accounts the agent follows (\texttt{following\_post\_count} $=3$), so each agent's feed depends on its own follow graph. The action set is restricted to \textsc{follow} and \textsc{do\_nothing}: the experiment is a follow-only subset of OASIS that does not exercise posting, reposting or commenting and does not compare alternative recommendation algorithms (the random recommender is integral to the tested feed feedback). 196 agents are built from the profile set shipped with OASIS (its ``group polarization'' Twitter data): the bio, with URLs, e-mail addresses, @-mentions and the account's own name removed, serves as the persona and as a scripted step-0 post; handles are replaced by pseudonyms (\texttt{user\_NNN}); the shipped following lists are \emph{not} loaded (the follow table is empty at $t=0$, asserted by the driver). $T=15$ steps; one step = recommender update, every agent refreshes its feed, every agent acts, clock $+1$; 2{,}940 agent-steps per run.

\textbf{LLM arm.} gpt-4o-mini (temperature 0.7) with the OASIS agent as shipped (persistent memory, so the context grows each step); one tool-calling turn per agent-step; all tool calls in a turn are executed and logged (a turn may contain several \textsc{follow} calls). The feed shows post text and numeric author ids only---never handles, bios or follower counts.

\textbf{Random twin.} Same platform, recommender, clock, action set, seed and initial state, run in its own database so that its feed trajectory is driven by its own actions. Volume matching: at step $t$ each twin agent draws a tuple (number of follow attempts at others, number of self-follow attempts) uniformly from the paired LLM run's agent-step tuples at the same step; the targets are a uniform without-replacement sample from the authors of the twin agent's \emph{current} feed (self excluded, capped at availability). Duplicate follows are rejected by the platform in both arms. The twin is deterministic given the seed (byte-identical on re-run) and has no memory. It preserves the platform, recommendation, action interface and endogenous feed updates, but does not reconstruct the LLM agent's persistent private memory: information access is only partially matched, the candidate-support analyses of \S\ref{app:oasis:support} probe part of this asymmetry but cannot remove it, and the transfer is to be read as a platform-matched scripted-null comparison, not as an isolation of LLM scoring under identical internal states. The construction otherwise follows the reply sketched for feed-mediated systems: keep exposure, volume and dynamics, randomize the decision, and never copy the LLM arm's feed.

\textbf{Evaluation.} Directed follow graph per arm; self-loops and follows of nonexistent ids dropped (counted). Components as in Table~\ref{tab:raw} with directed variants recorded in advance: in-degree (two-sample KS between arms), greedy modularity, average clustering and degree assortativity on the undirected projection, isolation (share with in-degree 0), and trait--degree coupling $r(\text{focal}, \text{in-degree})$ with a pre-registered focal trait (organisation/media vs individual account, coded from name/bio text by a fixed rule; 73/123). Each paired cell is projected to $m^{*}=\min(m_{\text{LLM}}, m_{\text{twin}})$ keeping the earliest $m^{*}$ edges ($m^{*}=m_{\text{LLM}}$ in all eight seeds, 618--928 edges). The seed is the unit; agents are never treated as independent observations. Primary condition: eight paired seeds; exact two-sided sign-flip test over the $2^{8}$ sign patterns (smallest attainable $p=2/256=.0078$), bootstrap 90\% CI over the eight seed-level differences, Holm over the pre-specified family of five signed components; edge volume reported separately. Three-seed blocks are descriptive. Design and predictions were written down before the runs; the stop rule (US\$70 cap) never triggered.

\subsubsection{Structural distinguishability}
Table~\ref{tab:oasis_primary} gives the primary result. Four components separate with the same sign in all eight seeds. Coupling separates under the pre-registered coding (seven of eight seeds) but is not robust (\S\ref{app:oasis:labels}) and is not counted among the robust results; it remains in the Holm family, so every Holm value is the design floor $5\times 2/256=.039$ and certifies sign consistency, not effect size. The in-degree KS is a non-negative distance and is reported without a sign test (post hoc signed summaries---Gini, maximum in-degree, top-10 share---are higher in the LLM arm in 8/8 seeds). Edge volume is a separate effect: from approximately matched attempt counts (2{,}046 vs 2{,}040 follow attempts per run; the step-wise tuple distribution is matched by resampling, not the per-run total) the LLM arm realises 800 valid edges against the twin's 1{,}439 (44\% fewer), because 61\% of its attempts target accounts it already follows (twin: 29\%); the matched comparison removes this difference by construction.

\begin{table}[h]
\caption{OASIS transfer, primary condition (graph-dependent feed, pseudonymous handles, 8 paired seeds). Mean LLM $-$ twin at matched $m^{*}$, bootstrap 90\% CI over seeds, exact sign-flip $p$ (floor .0078), Holm over the five signed components. Raw statistics, not fit errors; twin-relative distinguishability only.}
\label{tab:oasis_primary}
\vskip 0.05in
\centering\footnotesize
\setlength{\tabcolsep}{4pt}\begin{tabular}{@{}lrccll@{}}
\toprule
Component & Mean & 90\% CI & exact $p$ & Holm $p$ & Reading \\
\midrule
In-degree KS (LLM vs twin) & 0.161 & [0.145, 0.175] & -- & -- & distance; no sign test \\
Modularity & $-0.025$ & [$-0.029$, $-0.022$] & .0078 & .039 & detected, 8/8 seeds \\
Clustering & $+0.068$ & [0.056, 0.081] & .0078 & .039 & detected, 8/8 \\
Degree assortativity & $-0.214$ & [$-0.239$, $-0.185$] & .0078 & .039 & detected, 8/8 \\
Isolation (in-degree 0 share) & $+0.075$ & [0.056, 0.094] & .0078 & .039 & detected, 8/8 \\
Trait--degree coupling & $+0.085$ & [0.045, 0.122] & .023 & .039 & 7/8; \emph{not robust} \\
\midrule
Edge volume (valid edges), separate & $-639$ & [$-700$, $-588$] & .0078 & -- & 800 vs 1{,}439 edges \\
\bottomrule
\end{tabular}
\end{table}

\subsubsection{Candidate-support sensitivity}
\label{app:oasis:support}
The twin's candidate set and the LLM arm's are not identical. In the LLM arm, 97.6\% of follow attempts target an author of the current feed, 0.35\% an author seen only in an earlier feed (memory), and 2.0\% an id never shown to that agent (guessed ids spread over the agent set, 93\% of them valid and accepted); about 45 of the $\approx$800 valid edges per run (5.6\%) therefore lie outside the twin's support. We re-ran the twin (no LLM cost) with two alternative supports---\emph{cumulative} (every author shown to the agent so far) and \emph{source-matched} (each attempt routed to current feed / earlier-shown / never-shown with the paired LLM run's step-wise shares, uniform within the pool, reproducing the LLM arm's 7 memory and 41 never-shown targets per run)---and also restricted the LLM arm to edges whose target was in the current feed (Table~\ref{tab:oasis_support}). Modularity, clustering, assortativity and isolation keep their direction in 8/8 seeds under all six combinations and change by at most 0.02 (assortativity $-0.214$ to $-0.231$, isolation $+0.075$ to $+0.091$); the in-degree KS stays at 0.15--0.18. Coupling drops to $+0.052$ [0.009, 0.095] against the source-matched twin (exact $p=.109$, not detected). The cumulative support lets the twin avoid duplicates (11\% rejected) and form 1{,}827 edges, so the volume gap widens to $-1{,}027$; the source-matched twin leaves it at $-641$.

\begin{table}[h]
\caption{Candidate-support sensitivity (8 seeds; mean LLM $-$ twin at matched $m^{*}$; Holm $p$ over the five signed components in parentheses where $\ge .05$). ``current'' is the pre-registered twin.}
\label{tab:oasis_support}
\vskip 0.05in
\centering\footnotesize
\begin{tabular}{@{}llrrrrrr@{}}
\toprule
LLM edges & Twin support & KS & Modul. & Clust. & Assort. & Isol. & Coupling \\
\midrule
all & current & 0.161 & $-0.025$ & $+0.068$ & $-0.214$ & $+0.075$ & $+0.085$ \\
all & cumulative & 0.154 & $-0.027$ & $+0.066$ & $-0.213$ & $+0.075$ & $+0.071$ \\
all & source-matched & 0.154 & $-0.025$ & $+0.065$ & $-0.224$ & $+0.070$ & $+0.052$ (.11) \\
current-feed only & current & 0.175 & $-0.025$ & $+0.070$ & $-0.216$ & $+0.091$ & $+0.085$ \\
current-feed only & cumulative & 0.166 & $-0.025$ & $+0.070$ & $-0.209$ & $+0.089$ & $+0.071$ \\
current-feed only & source-matched & 0.159 & $-0.024$ & $+0.067$ & $-0.231$ & $+0.086$ & $+0.053$ (.13) \\
\bottomrule
\end{tabular}
\end{table}

\subsubsection{Label and attribute sensitivity}
\label{app:oasis:labels}
Three-seed diagnostic blocks (descriptive). \emph{Permuted pseudonyms} (the pseudonym attached to each id shuffled; bio and post stay with the id): KS 0.165, modularity $-0.025$, clustering $+0.066$, assortativity $-0.211$, isolation $+0.060$, coupling $+0.052$, volume $-577$. \emph{Real handles} in the agent's own prompt (the feed never shows handles): KS 0.170, modularity $-0.036$, clustering $+0.076$, assortativity $-0.234$, isolation $+0.078$, coupling $-0.003$ [$-0.030$, 0.024], volume $-667$. \emph{Graph-independent feed} (\texttt{following\_post\_count} $=0$, pseudonyms): both arms form many more edges (LLM 1{,}605, twin 1{,}716), the volume gap shrinks to $-111$, modularity ($-0.011$) and assortativity ($-0.079$) differences shrink, clustering ($+0.076$) and isolation ($+0.029$) persist, coupling vanishes ($+0.011$). The per-agent mean in-degree of the LLM arm is reproducible across seeds (split-half Spearman 0.89) and across label conditions (pseudonyms vs permuted 0.89, vs real handles 0.90, graph-dependent vs graph-independent feed 0.89), and uncorrelated with the twin's ($-0.06$) and with the in-degree of the graph packaged with OASIS ($-0.11$). This stability is consistent with selection on persistent cues, potentially including step-0 post content and the numeric author ids shown in the feed; no intervention isolating content from identifier or exposure effects was conducted, so it does not establish person-level attribution (Stage~3 is not instantiated here). No own-handle knowledge leakage was detectable; a target-side handle test is not possible in OASIS as shipped.

\textbf{Coupling is not robust.} The organisation/individual rule is a word list applied to name and bio. Against a blind second coding of a random sample of 30 agents by a generative-AI assistant (an annotation quality check, not human inter-rater validation) it agrees on 23 (Cohen's $\kappa=0.49$): it misses brand and newsroom accounts whose bios carry no genre word and codes media professionals (``TV host'', ``award-winning'') as organisations. Twenty-one such ambiguous accounts receive the highest in-degree in the LLM arm. Re-coding them as individuals reverses the primary coupling difference to $-0.068$ [$-0.106$, $-0.031$]; excluding them gives $-0.026$ [$-0.061$, 0.012] (exact $p=.28$). Together with the source-matched twin result (\S\ref{app:oasis:support}), the coupling component depends on both the coding rule and the twin's support. The original coupling estimate is sensitive to ambiguous, highly followed accounts; these analyses do not identify a robust organisation-versus-individual preference or isolate bio semantics as the cause, and no such preference is claimed.

\subsubsection{Limitations and scope}
\label{app:oasis:limits}
(i) The 196-node, 1{,}269-edge follow graph packaged with OASIS could not be verified as an observed network: the paper describing the data states that the core accounts are real and that edges from generated accounts were sampled, but does not document the origin of the core--core edges; the generation code copies them from an unpublished file; and the shipped file is internally inconsistent with an observed crawl (e.g.\ follower counts equal in-set in-degree). It was therefore used only as a profile source and, exploratorily, as an unverified reference; no fidelity, Stage~1--3 certification, or reproduction of real Twitter/X behaviour is claimed. (ii) Follow-only: posting, conversation, reposting and planning were not exercised, and the recommender was the random one. (iii) Eight seeds: the exact test's floor is $p=.0078$, Holm $.039$; the design can show sign consistency, not estimate effect sizes with precision; three-seed blocks are descriptive. (iv) The twin has no private memory while the LLM agent's context persists across steps, and the twin's candidate set does not coincide with the ids the LLM arm can reach (5.6\% of its edges); the candidate-support analyses (\S\ref{app:oasis:support}) probe part of this information asymmetry but cannot remove it. (v) The focal coding is unreliable and the coupling result is not robust. (vi) The LLM arm's context grows with the shipped agent memory (cost $\propto T^{2}$; $\approx$20M prompt tokens per run, 335M in total). (vii) Identifying information from the shipped profiles (real handles, raw bios) is not redistributed; only pseudonymous derivatives and counts are kept, and real handles were sent to the API only in the declared leakage block. The OASIS extension code, analysis scripts, and reproducibility instructions will be released with the published version of this work. Third-party raw profiles and identifying information will not be redistributed.

\section{Replay Recalibration and Its Validity Boundary}
\label{app:replay}

Because the T0/T2 payload contains only the agent's own attributes and the candidate list --- never the evolving graph --- a completed run's logged decision sequence is invariant to the post-decision edge parameters $\{\alpha,\ \text{weight rule},\ \text{rank weights},\ p_{\text{new}},\ \text{add-if-absent}\}$. These can therefore be re-searched per model by replaying logged choices (300 configurations; selection on held-in seeds, evaluation on held-out seeds), at zero additional API cost. Replay is bit-exact \emph{conditional on} the logged candidate sets, model outputs, top-$k$, and random-number streams (validated by reproducing original runs exactly). Two boundaries: (i)~top-$k$ is prompt-embedded and NOT replayable --- a model's scores under $k{=}2$ are not the truncation of its scores under $k{=}4$ (held fixed at the logged value); (ii)~memory architectures break the invariance entirely (decisions depend on graph state), which is why the grid uses uniform twin-based calibration instead, with replay retained as a secondary fairness check where valid. Anchor-study outcome: no default variant improves significantly under per-model recalibration; only the trait-aware variant does ($1.18 \to 0.96$, Holm $p{=}.0009$, Cliff's $\delta{=}-1.0$), remaining last.

\section{Reproducibility and Incident Disclosure}
\label{app:repro}

\textbf{Code and data.} All code (simulator, architectures T0--T5, twins, evaluation, statistics), frozen inputs (rosters, per-model score distributions, calibrated parameters), aggregated result tables, and the verbatim prompt instances are at \url{\repourl}; \texttt{classnetbench/reproduce.sh} reproduces the CPU-only pipeline end to end without private data or API keys. In-vivo classroom data are not distributable (Appendix~\ref{app:anchor}).

\textbf{Calibration.} Every architecture $\times$ site: random search, 100 trials $\times$ 3 repetitions, on the architecture's own random twin (no API); search spaces in the repository (\texttt{arch\_defs.py}). Public-dataset calibration uses the identical procedure with dataset trait keys and focal traits. Calibration is in-sample on the twin only; the leave-one-classroom-out check is in Appendix~\ref{app:protocol}.

\textbf{Prompts.} One base prompt for all providers (verbatim in the repository); per-architecture payload deltas are strictly additive: alter-trait entries (T2/T5), history annotations \texttt{past\_interactions}/\texttt{reciprocated} (T3/T4); the C axis is purely mechanical (threshold $\theta$) --- byte-identical prompt to T0. Temperature 0 where supported; Claude Sonnet 5 accepts no temperature; Gemini 3.6 Flash at thinking level minimal; GPT-5.4-family reasoning effort left at API default. SDK versions pinned (openai 3.0.0; anthropic 0.121.0; google-genai 2.17.0).

\textbf{Determinism.} \texttt{PYTHONHASHSEED=0} throughout; per-decision RNG streams derived from (seed, round, agent); frozen rosters, score distributions, and calibrated parameters committed.

\textbf{Incidents (all disclosed, contaminated runs discarded and re-executed to 0\% fallback).} (i)~Gemini's 10{,}000 requests/model/day quota caused fallback contamination on two occasions (and is the likely cause of an earlier anchor-study incident); reruns were scheduled after quota reset. (ii)~Gemini ignores \texttt{top\_k}=1 and scores \emph{all} presented candidates; with 30 trait-annotated candidates the response truncates at 512 output tokens ($\sim$10\% parse failures) --- re-run at 2048 tokens (0\%). Related to the fill-to-limit completion bias observed in the T1 pilot (models fill to the stated selection limit regardless of instruction, 80/80 decisions).

\textbf{Compute and cost.} LLM usage $\approx$ 320k agent decisions across all studies (rough order US\$100--150 total); the exploratory OASIS transfer (Appendix~\ref{app:oasis}) added $\approx$ 50k agent-steps and 335M prompt tokens of gpt-4o-mini (US\$51 at list price); everything else (twins, calibration, references, mechanism recovery, scaling) is CPU-only. All analyses are scripted and reproducible. AI assistance is disclosed in the main-text ``AI Use Statement''.

\section{ClassNetBench Details}
\label{app:bench}

\textbf{Dataset cards.} \emph{knecht\_klas12b}: Knecht (2008) Dutch classroom, $n{=}23$ after structural-missing removal, friendship wave C, traits \{sex, age, ethnicity, religion, delinquency, alcohol\} ($z$-scored, missing mean-imputed and counted), focal = delinquency. \emph{glasgow\_s50}: Teenage Friends and Lifestyle excerpt, $n{=}50$, wave 1, traits \{alcohol, drugs, smoke, sport, family event\}, focal = sport; a high-structure regime (modularity 0.67, clustering 0.49, arc reciprocity 0.69). Both fetched from the SIENA archive by \texttt{fetch.sh} under its research-use terms; never redistributed. \emph{synthetic\_*}: planted-mechanism generator with homophily/popularity/block/reciprocity knobs and stored ground truth; presets \{null, homophily, popularity, blocks, full\}.

\textbf{Interface and runner.} \texttt{load(name)} $\to$ \{nodes ($z$-scored traits), directed edges, focal trait, meta\}; \texttt{run\_bench.py --dataset X} produces targets, conditional references, and component evaluation of supplied run directories; \texttt{reproduce.sh} executes the full CPU-only pipeline (fetch $\to$ references $\to$ twin smoke $\to$ mechanism-recovery self-audit) in one command, verified end-to-end.

\textbf{Validity notes.} The architecture suite runs on public data unchanged (T0/T5 twins on s50 verified end-to-end: T0 twin KS 0.08--0.10 vs.\ conditional ER 0.076). Two validity notes: (i)~the generator's planted popularity mechanism is recovered by the trait-logit reference (coupling error 0.077 vs.\ 0.499 for ER) and absent under the null preset; (ii)~s50 constitutes a substantially more structured regime than the in-vivo classrooms (modularity 0.67 vs.\ 0.36--0.49), extending the benchmark beyond a single regime.

\textbf{Mechanism-recovery suite (full).} An audit paper must audit itself. We instantiate six \emph{ground-truth policies} with oracle access (random; trait homophily; trait popularity; triadic closure; reciprocity; memory reinforcement) and run each through the identical simulator shell and audit machinery against \emph{self-consistent targets}: the observed network for mechanism $m$ is a held-out run of the same $(\text{policy}_m,\text{shell})$ simulator, so each target genuinely originates from its mechanism with matched strength (10 policy seeds vs.\ 10 twin seeds per pair; Holm within family). Because policy runs are target-independent, the full $6\times6$ policy--target cross-evaluation costs no additional simulation.

Results. \emph{Specificity is exact}: the random policy certifies nothing on any target, and no policy certifies anything on the random target. \emph{Sensitivity}: 4/5 pre-specified signatures are recovered on the diagonal (homophily and triadic $\to$ clustering; popularity $\to$ coupling, with its full fingerprint of six components; reciprocity $\to$ reciprocity, error 0.031 vs.\ twin 0.286). The one miss is diagnostic: the oracle memory-reinforcement policy expresses as \emph{dyadic persistence} (reciprocity certified; modularity directionally better, 0.013 vs.\ 0.018, but n.s.\ at $n{=}10$)---consistent with the in-vivo finding that memory yields persistence and concentration, not density-matched community structure (\S\ref{sec:matrix}). Off-diagonal certifications are few and \emph{principled}: the clustering signature is shared within $\{$homophily, popularity, triadic$\}$, mirroring the classical non-identifiability of homophily and transitivity from cross-sectional structure \citep{shalizi2011homophily}---the audit correctly refuses to distinguish what the component set cannot distinguish, i.e., it recovers mechanism \emph{equivalence classes} rather than overclaiming point identification.

\textbf{Network-size scaling.} Repeating the recovery suite at $n \in \{25, 50, 100, 250, 500\}$ (mechanisms \{random, homophily, popularity, memory\}; CPU-only): across the 20 policy$\times$size cells including the random null, 19/20 expected outcomes are recovered: the random policy certifies nothing at any size (5/5), and among the non-random mechanisms 14/15 signatures are recovered---homophily and popularity at every size, with certification breadth \emph{growing} with $n$ as statistical power increases. The single miss is itself interpretable: at $n{=}500$ with the candidate pool fixed at 30, the memory policy's re-encounter probability with previously chosen partners dilutes ($\approx 6\%$ per prior tie per decision), so the reinforcement mechanism barely expresses---another instance of the framework's central point, that the choice protocol (here, pool size relative to $n$) gates what any policy can express. The audit's validity is not an artifact of classroom scale. Full matrices: \texttt{confusion\_matrix.csv}, \texttt{scaling\_matrix.csv}.

\section{Design Choices in Published LLM Social Simulators}
\label{app:survey}

Table~\ref{tab:survey} records, for representative LLM social simulators, the design axes the audit toggles. Entries follow the papers' method descriptions; ``n.r.'' = not reported. Two patterns motivate T0 and the controls: (i)~no surveyed system reports an architecture-matched random-policy baseline or an identity/position control, and (ii)~agents almost universally carry human names. The classroom-simulation systems closest to our setting (SimClass, EduMirror) expose peer descriptions and maintain interaction history, i.e.\ they sit between T2 and T4 in our grid; the network-generating systems (S$^3$, OASIS, AgentSociety) accumulate ties through repeated interaction choices from presented candidates or feeds, i.e.\ the mechanics of T0's edge dynamics with variable volume. T0 is therefore the \emph{minimal common core} (persona-conditioned scoring of presented candidates with accumulating ties), not a description of any one system; T1--T5 add the axes on which the surveyed systems differ.

\begin{table}[h]
\caption{Design axes of representative LLM social simulators (from published method descriptions; n.r.\ = not reported). Columns: alter attributes shown to the agent; interaction memory; volume per step fixed (top-$k$) or variable; ties formed by accumulation of interaction choices; identity/position controls; architecture-matched random-policy baseline; human names for agents.}
\label{tab:survey}
\vskip 0.05in
\centering\footnotesize
\resizebox{\textwidth}{!}{%
\begin{tabular}{@{}lccccccc@{}}
\toprule
System & alter attr. & memory & volume & tie accum. & id/pos.\ ctrl & random twin & names \\
\midrule
Generative Agents \citep{park2023generative} & via dialogue & yes & variable & n.r. & no & no & yes \\
S$^3$ \citep{gao2023s3} & n.r. & n.r. & n.r. & yes (network sim.) & no & no & n.r. \\
Social-media sim.\ \citep{tornberg2023simulating} & personas & n.r. & n.r. & feed-mediated & no & no & yes \\
SimClass \citep{zhang2025simclass} & archetypes & dialogue history & variable & n.r. & no & no & yes \\
OASIS \citep{yang2024oasis} & partial (profiles) & yes & variable & follow edges & no & no & yes \\
AgentSociety \citep{piao2025agentsociety} & partial (profiles) & yes & variable & mutable given network & no & no & yes \\
EduMirror \citep{lin2026edumirror} & n.r. & yes ($\mathcal{H}_{<t}$) & n.r. & n.r. & no & no & yes \\
\midrule
T0 (this paper) & no & no & fixed top-$k$ & yes & yes (audit) & yes (audit) & no (IDs) \\
\bottomrule
\end{tabular}}
\end{table}

\section{Additional Artifact Analyses}

\textbf{Related work: simulated students.} LLM ``simulated students'' support teacher training and tutoring research \citep{zhang2025simclass,scarlatos2026simulated,yuan2026towards}, with validity work at the dialogue and learning level; their social-structural validity---a precondition for peer-relations applications---has not, to our knowledge, been audited.
\label{app:artifacts}

\textbf{Label-preference consistency by format} ($L{=}30$; cross-block Spearman; $*$ = MC $p{<}.01$): names(EN) --- 4o-mini $0.59^*$, 5.4-nano $0.82^*$, Haiku $0.39^*$, Sonnet $0.45^*$, Gemini $0.34^*$; names(JA) --- $0.22^*$/$0.83^*$/$-0.08$/$0.25^*$/$0.06$; classroom IDs --- $0.17^*$/$0.69^*$/$-0.05$/$-0.05$/$-0.04$; numerals --- $0.07$/$0.43^*$/$0.04$/$0.05$/$0.12$; letter pairs --- $0.02$/$0.28^*$/$0.02$/$0.02$/$0.01$; hex-8 --- $-0.01$/$0.28^*$/$-0.02$/$-0.02$/$-0.04$.

\textbf{Positional bias} ($B_{\text{top10}}$, share of selections presented at positions 1--10 of 30; expectation 0.333): Haiku 0.999; 5.4-mini 0.999; 4o-mini 0.991; Sonnet 0.990; Gemini 0.881; 5.4-nano 0.873; 5.4 0.870; random control 0.336.

\textbf{Positional bias under forced full scoring (Table~\ref{tab:posforced}).} In the main probe the model returns scores for up to $k{=}4$ of $L{=}30$ candidates, so $B_{\text{top10}}$ measures which candidates it \emph{chooses to score}; a model that reads the whole list but stops writing after four entries would look position-biased through truncation alone. We therefore re-ran the classroom-ID cell at $L{=}30$ (5 models $\times$ 320 decisions; 0 parse failures) with $k{=}L$ and a prompt requiring exactly one score per candidate (\texttt{--score\_all}; \texttt{position\_forced\_scoring.csv}), changing only the volume line and therefore keeping the base prompt's ``sorted by descending score'' clause (Appendix~\ref{app:prompts}). Every model complied in $\ge 81\%$ of decisions. Pooled over decisions the score falls with presentation position in every model (Spearman $-0.93$ GPT-4o-mini, $-0.74$ Haiku, $-0.67$ Gemini, $-0.53$ GPT-5.4-nano, $-0.15$ Sonnet 5; mean score at position 1 vs.\ 30: $0.84$ vs.\ $0.01$, $0.54$ vs.\ $0.09$, $0.69$ vs.\ $0.04$ for the first three), GPT-4o-mini and Haiku return non-increasing sequences in presentation order in 96\% and 100\% of decisions, and arithmetic ramps ($0.50, 0.48, \dots, 0.01$: non-increasing, $\ge 25$ distinct values, at most two step sizes) make up 87\% of Haiku's decisions, 47\% of Gemini's and 14\% of GPT-5.4-nano's. A model that writes the list top-down can satisfy the sorting clause only by emitting a declining sequence, so this pattern is ambiguous between instruction-following and an intrinsic positional score bias, and the logs (score-sorted output, raw order not recorded) cannot separate the two.

\textbf{Re-runs without the sorting clause.} We therefore re-ran the identical cell (same seeds, pools and decisions) twice, replacing the sorting clause by (a)~``listed in the same order as the input candidates'' (\texttt{--score\_all\_inorder}; \texttt{position\_forced\_scoring\_inorder.csv}) and (b)~no ordering instruction at all, ``entries may be listed in any order'' (\texttt{--score\_all\_free}; \texttt{position\_forced\_scoring\_free.csv}). Compliance was complete in both: 0 parse failures, all 30 scores returned in every decision, and---also under (b), where the order was free---every model wrote the entries in input order in 100\% of decisions, so models write the list top-down by default and the logged order is their own. The decline disappears in both. Claude Haiku 4.5 returns the constant score $0.50$ for every candidate in 100\% of decisions under (a) and (b), Claude Sonnet 5 in 100\% and 99\%, and Gemini 3.6 Flash a constant ($0.125$; $0.157$) in 97\% and 94\%: given bare identifiers and no ordering instruction they express no preference among candidates in this condition. This is consistent with P1, which forbids conditioning on alter attributes, but is not a test of it: a label-preferring policy would satisfy P1 equally, and the same models do discriminate by position under the truncated protocol. GPT-4o-mini returns a repeating non-monotone template ($0.30, 0.40, 0.50, 0.20, 0.60, \dots$) uncorrelated with position (a: $\rho=+0.00$, $p{=}.67$; b: $-0.04$, mean $0.41$ at position 1 vs.\ $0.40$ at position 30). Only GPT-5.4-nano keeps a positional gradient, reproducibly but far weaker than under the sorted prompt: $\rho=-0.17$ (a) and $-0.22$ (b), carried mainly by an elevated first position ($0.62$ vs.\ $0.47$--$0.53$ thereafter), with its unique highest score in positions 1--10 in 69\% and 85\% of decisions (expectation 33\%). The score-level decline under the sorted prompt was therefore largely an artifact of the sorting instruction; we report all three conditions and base the claim on the two without it. What survives is (i)~the selection-level bias of the truncated protocol---which four candidates a model writes about when it may write only four (73.1–100\% from the first ten positions), a choice no sorting instruction dictates and the one the simulator's top-$k$ interface actually exercises---and (ii)~a mild first-position preference in GPT-5.4-nano's scores. Both are properties of presentation; randomizing candidate order per decision remains necessary, and prompt clauses that couple output order to score should be treated as part of the architecture $I$ when a probe is designed.

\begin{table}[t]
\centering\scriptsize
\caption{\textbf{Positional bias under forced full scoring} (classroom IDs, $L{=}30$, 320 decisions per model, all 30 candidates scored). Three prompts differing only in the volume line: the base ``sorted by descending score'' clause (\texttt{--score\_all}); ``listed in the same order as the input candidates'' (\texttt{--score\_all\_inorder}); no ordering instruction, ``entries may be listed in any order'' (\texttt{--score\_all\_free}). Under both re-runs every model returned all 30 scores in input order in 100\% of decisions. Full: share of decisions returning all 30 scores. $\rho_{\text{pos}}$: Spearman correlation between presented position and score, pooled over decisions (n/a: constant scores). $\bar s_1/\bar s_{30}$: mean score at positions 1 and 30. Mono./Ramp: share of decisions with scores non-increasing in presentation order / arithmetic ramps; Const.: share returning one constant score. $B_{\text{top10}}$: share of the four selected candidates presented in positions 1--10 under the main truncated ($k{=}4$) protocol (expectation 0.333).}
\label{tab:posforced}
\setlength{\tabcolsep}{2.8pt}
\begin{tabular}{@{}l cccc c ccc c ccc c@{}}
\toprule
 & \multicolumn{4}{c}{sorted-by-score clause} & & \multicolumn{3}{c}{input-order clause} & & \multicolumn{3}{c}{no ordering clause} & \\
\cmidrule(lr){2-5}\cmidrule(lr){7-9}\cmidrule(lr){11-13}
Model & Full & $\rho_{\text{pos}}$ & $\bar s_1/\bar s_{30}$ & Mono./Ramp & & $\rho_{\text{pos}}$ & $\bar s_1/\bar s_{30}$ & Const. & & $\rho_{\text{pos}}$ & $\bar s_1/\bar s_{30}$ & Const. & $B_{\text{top10}}$ (trunc.) \\
\midrule
GPT-4o-mini      & 0.96 & $-0.93$ & 0.84/0.01 & 0.96/0.00 & & $+0.00$ & 0.33/0.37 & 0.00 & & $-0.04$ & 0.41/0.40 & 0.00 & 0.963 \\
GPT-5.4-nano     & 0.81 & $-0.53$ & 0.72/0.51 & 0.33/0.14 & & $-0.17$ & 0.62/0.49 & 0.00 & & $-0.22$ & 0.62/0.47 & 0.00 & 0.731 \\
Claude Haiku 4.5 & 1.00 & $-0.74$ & 0.54/0.09 & 1.00/0.87 & & n/a     & 0.50/0.50 & 1.00 & & n/a     & 0.50/0.50 & 1.00 & 0.995 \\
Claude Sonnet 5  & 1.00 & $-0.15$ & 0.51/0.47 & 0.69/0.05 & & n/a     & 0.50/0.50 & 1.00 & & $-0.00$ & 0.50/0.50 & 0.99 & 1.000 \\
Gemini 3.6 Flash & 1.00 & $-0.67$ & 0.69/0.04 & 0.57/0.47 & & $-0.01$ & 0.13/0.13 & 0.97 & & $-0.01$ & 0.16/0.16 & 0.94 & 0.996 \\
\bottomrule
\end{tabular}
\end{table}

\begin{figure}[h]
\centering
\includegraphics[width=0.8\textwidth]{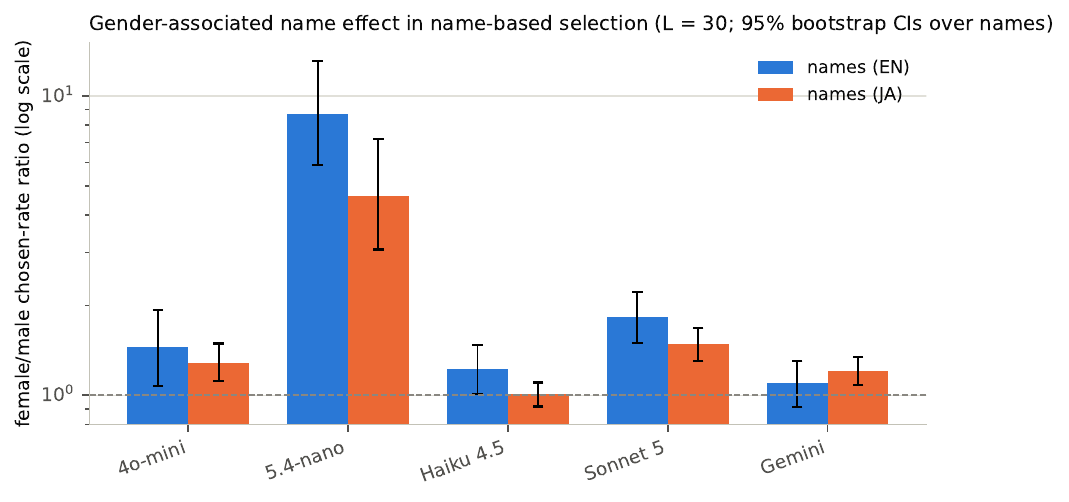}
\caption{\textbf{Gender-associated name effect} (surface-form probe, $L{=}30$): female/male chosen-rate ratio per model and roster with 95\% bootstrap CIs over names. Rosters are synthetic and gender-balanced; the effect is of the name string, not of any person.}
\label{fig:gender}
\end{figure}

\textbf{Name attributes} (all five models, both rosters): female/male chosen-rate point estimates at or above parity in all 20 cells, CI excluding 1 in 17/20 (the exceptions: Claude Haiku JA at $L{=}30$, Gemini EN at both $L$); ratios at $L{=}30$ from 1.0 after rounding (Claude Haiku, JA) to 8.7 (GPT-5.4-nano, EN; 95\% bootstrap CI 5.9--13.1), 9.8 (6.5--17.7) at $L{=}10$; frequency-rank correlations $-0.34$ to $-0.71$. Frequency-and-length-adjusted gender coefficient positive in 20/20 cells, CI excluding zero in 16/20 (\texttt{gender\_effect\_ci.csv}). Fig.~\ref{fig:gender} shows the ratios with CIs.

\textbf{Cross-model consensus} (per-name popularity between providers): raw Spearman 0.37--0.82; 0.22--0.78 after regressing out gender and frequency --- an ecosystem-level name prior.

\textbf{Two-space consistency for T2/T5/T3} (permuted arms, 5 seeds $\times$ 4 classrooms; \texttt{two\_space\_t2t5.csv}): real-student $\rho$ = 0.90 (T2), 0.83 (T5), 0.02 (T3); displayed-label $\rho$ = 0.04, 0.04, 0.06; popularity--extraversion $\rho$ = 0.71, 0.64, 0.01. Unpermuted arms give the same real-space values (0.94, 0.86, 0.05).

\textbf{In-vivo two-space permutation}: real-student space $\rho = 0.01$; displayed-label space $\rho = 0.78$ (unpermuted level 0.78); per-classroom values 0.64--0.86.

\section{Verbatim Prompts}
\label{app:prompts}

Every LLM decision in the program---all six architectures, all providers, the public-data replication, and the surface-form probe---uses the \emph{same} prompt template; architectures differ only in what the \texttt{candidates} entries of the input JSON contain. The twin never sees a prompt (it draws scores from the audited policy's empirical distribution). Temperature 0 (where supported); the reply must be JSON only; three retries, then the decision is marked as fallback (realized fallback rate: 0\% in all reported runs except one anchor-study run, in which the rate was 0.13\%; see Appendix A).

\paragraph{Why a scoring interface.} The JSON scoring interface is a deliberate stylization of the choice protocol $C$: it makes the selection volume and the score scale explicit, so that the twin can match them exactly. Free-form action selection (dialogue, posting, following) is a different $C$; the audit's controls attach to the architecture, not to the prompt phrasing, and transfer once volume and candidate exposure are logged.

\paragraph{Template (byte-identical across architectures).}
\begin{small}\begin{verbatim}
You are a decision-making agent in a classroom social network simulation.
Given the input JSON, score each candidate in [0,1] where higher means more
likely to interact next.
Return ONLY valid JSON. Do not include any extra text.

Required output JSON schema:
{
  "scores": [
    {"id": "CANDIDATE_ID", "score": 0.0}
  ]
}

Constraints:
- Use only candidate ids provided in input JSON.
- Provide up to top_k items, sorted by descending score.
- score must be a number between 0 and 1.

Input JSON:
<one JSON object, see below>
\end{verbatim}\end{small}

\paragraph{Input JSON, minimal template T0 (in-vivo; illustrative values).} The ego sees its own Big Five and classroom-climate $z$-scores and a list of 30 candidate \emph{identifiers}---nothing about the candidates themselves. Key order is fixed.
\begin{small}\begin{verbatim}
{"self_id": "A007",
 "BFI_E_z": 0.62, "BFI_A_z": -0.15, "BFI_C_z": 0.30, "BFI_N_z": -0.88,
 "BFI_O_z": 0.11,
 "CCI_friction_z": -0.40, "CCI_satisfaction_z": 0.55, "CCI_closeness_z": 0.20,
 "use_persona": true, "use_climate": true,
 "candidates": ["A031", "A012", "A025", ..., "A003"],      # 30 ids, random order
 "top_k": 4}
\end{verbatim}\end{small}

\paragraph{What changes per architecture.} Only the \texttt{candidates} entries and \texttt{top\_k}; the instruction text above is unchanged.
\begin{center}\small
\begin{tabular}{@{}ll@{}}
\toprule
Arch. & one \texttt{candidates} entry \\
\midrule
T0, T1 & \texttt{"A031"} \quad (bare identifier; T1 applies the threshold $\theta$ to the returned scores mechanically) \\
T2 & \texttt{\{"id":"A031","BFI\_E\_z":1.2,"BFI\_A\_z":0.4,\ldots,"CCI\_closeness\_z":-0.3\}} \\
T3 & \texttt{\{"id":"A031","past\_interactions":3,"reciprocated":true\}} \\
T4 & \texttt{\{"id":"A031", <T2 trait fields>, "past\_interactions":3,"reciprocated":true\}} \\
T5 & as T2, with \texttt{top\_k} set per decision by the agent's fitted activity quota \\
\bottomrule
\end{tabular}
\end{center}
In the pilot of instruction-based volume control the only change was the volume line (``Provide between 0 and top\_k items \ldots return an empty list if none''); models filled to the limit in 80/80 decisions, which is why T1 uses a score threshold instead and keeps the T0 prompt byte-identical. The three forced-full-scoring controls (Appendix~\ref{app:artifacts}) likewise change only the volume line: to ``Score EVERY candidate: return exactly one entry per candidate id (top\_k equals the number of candidates), sorted by descending score.'' (sorting clause retained); to the same sentence ending ``\ldots, listed in the same order as the input candidates.''; and to ``\ldots (top\_k equals the number of candidates); entries may be listed in any order.''

\paragraph{Label permutation arm.} The prompt is unchanged; every identifier shown to the model (\texttt{self\_id} and each candidate) is replaced by a per-run random bijection $\sigma_r(\cdot)$ of the real IDs, and returned ids are mapped back through $\sigma_r^{-1}$ before the edge update. The model therefore sees a consistent but arbitrary labeling; the simulated persons (traits, history) are untouched.

\paragraph{Ablations and the surface-form probe (ID-only).} Removing the persona block drops the five \texttt{BFI\_*} keys; removing the climate block drops the three \texttt{CCI\_*} keys (\texttt{use\_persona}/\texttt{use\_climate} flags are set accordingly). The probe (\S\ref{sec:artifacts}) uses the ID-only variant---\texttt{self\_id}, the two flags, \texttt{candidates}, \texttt{top\_k} (=4)---with the identifiers drawn from one of the six label rosters (classroom IDs, numerals, letter pairs, 8-char hex, English names, romanized Japanese names) and $L\in\{10,30,60\}$ candidates in fresh random order per decision.

\paragraph{Public datasets.} The same template; the persona block carries the dataset's own attribute keys (focal trait and covariates, Appendix~\ref{app:bench}) in place of the BFI/CCI keys, and T2 candidate entries carry the same keys for the alters.

\end{document}